\documentclass[a4paper,11pt]{article}
\pdfoutput=1 

\usepackage{jcappub} 

\usepackage[T1]{fontenc} 

\usepackage{booktabs}
\usepackage{amssymb}
\usepackage{afterpage}
\usepackage{tikz}
\usepackage{placeins}
\usetikzlibrary{arrows.meta,fit}
\usepackage{listings}
\makeatletter
\newcommand{\oneraggedpage}{\let\mytextbottom\@textbottom
  \let\mytexttop\@texttop
  \raggedbottom
  \afterpage{%
    \global\let\@textbottom\mytextbottom
\global\let\@texttop\mytexttop}}

\title{\boldmath Accelerated cosmological model comparison with DISCO}

\author[a,b]{Lawrence Berry,}
\author[c]{Nils Sch\"oneberg,}
\author[a,b]{Will Handley,}
\author[d,e]{and Oliver Hahn}

\affiliation[a]{Institute of Astronomy, University of Cambridge,\\
Madingley Road, Cambridge, CB3 0HA, U.K.}
\affiliation[b]{Kavli Institute for Cosmology, University of Cambridge,\\
Madingley Road, Cambridge, CB3 0HA, U.K.}
\affiliation[c]{Universit\"atssternwarte, Ludwig-Maximilians-Universit\"at M\"unchen,\\
Scheinerstra\ss e 1, 81679 M\"unchen, Germany}
\affiliation[d]{Department of Astrophysics, University of Vienna,\\
T\"urkenschanzstra\ss e 17, 1180 Vienna, Austria}
\affiliation[e]{Department of Mathematics, University of Vienna,\\
Oskar-Morgenstern-Platz 1, 1090 Vienna, Austria}

\emailAdd{ljb200@cam.ac.uk}
\emailAdd{nils.science@gmail.com}
\emailAdd{wh260@cam.ac.uk}
\emailAdd{oliver.hahn@univie.ac.at}

\abstract{We present an updated version of the \textsc{Disco-EB} differentiable
Einstein--Boltzmann solver and its extension to the CMB angular power spectra, \textsc{Disco-CMB}. The \textsc{Jax}-based solver is engineered to efficiently scale across the massively parallel compute cores of modern GPUs, and we have implemented symbolic tracing techniques that automatically determine the dependency structure and sparsity pattern of the system at compile time. The result is a flexible, easily modifiable and auto-differentiable code that is up to $\sim\!500\times$ more computationally efficient than \textsc{Class} and \textsc{Camb} when used as a CMB forward model, whilst retaining sub-percent accuracy and requiring no approximation schemes. We demonstrate the utility of our new highly parallelisable and auto-differentiable solver in three example analyses. First, we compare one-parameter extensions to $\Lambda$CDM utilising efficiently computed Bayesian model evidences with the inference pipeline running end-to-end on the GPU, computing more than 800,000 samples in less than 20 minutes. Second, profile likelihood optimisation can be performed simultaneously for the entire parameter grid with precise gradients, which we demonstrate for a massive neutrino profile likelihood. Third, Fisher forecast analyses such as for the Simons Observatory determination of $N_\mathrm{eff}$ and $H_0$ cleanly benefit from automatic differentiation, including through higher-order derivative corrections. The code is available at \url{https://github.com/cosmo-sims/DISCO-EB} and \url{https://github.com/cosmo-sims/DISCO-CMB}.}

\begin{document}

\arxivnumber{\ }

\maketitle
\flushbottom

\section{Introduction}
\label{sec:intro}

With just six free parameters, the flat $\Lambda$CDM concordance model of cosmology has been remarkably successful in describing the observed Universe over much of cosmic history. However, as a largely phenomenological model there remain several open questions, such as the nature of inflation (which would explain why the universe is spatially flat and homogeneous on large scales), dark matter (whose gravitational influence forms bound structures), and dark energy (which drives the universe's accelerated expansion at late times). Various so-called tensions between datasets have also emerged in recent years, such as the discrepancy between the Hubble constant inferred from the CMB and that measured locally from Type Ia supernovae \cite{Planck2018VI,Riess2022}, the preliminary evidence for evolving dark energy from the Dark Energy Spectroscopic Instrument (DESI) survey \cite{DESI2024,DESI2025}, the so-called $S_8$ tension between weak lensing and CMB measurements of the amplitude of matter fluctuations \cite{Asgari2021,Abbott2022}, the discrepancy between neutrino masses inferred from terrestrial oscillation experiments and cosmological observables \cite{DiValentino2025}, the observed under-abundance of primordial lithium \cite{Fields2011} and the CMB lensing anomaly \cite{DiValentino2019,Handley2021}. These tensions may be indicative of new physics beyond the concordance model, or they may be due to systematic errors in the data or analysis methods. In either case, they motivate a careful re-examination of the assumptions underlying the concordance model and a search for extensions that could resolve these tensions and open questions.

The cosmic microwave background (CMB), as a relatively clean dataset with few systematics or selection effects compared to galaxy surveys, is a particularly powerful probe of new physical models. Angular correlations in the fluctuations of the CMB temperature and polarisation maps, in the form of the CMB power spectra and other higher-order correlation functions, anchor modern large-scale-structure and CMB analyses, from the large scales which constrain the physics of inflation, to the small scales which constrain the physics of recombination and the growth of structure. The largest scales (whose precision limit is set by cosmic variance) have been well-measured by the Planck satellite \cite{Planck2018VI}, and the smallest scales (whose precision is limited by resolution and instrumental noise) have been and continue to be measured with increasingly sophisticated current and next-generation CMB experiments such as the Atacama Cosmology Telescope (ACT) \cite{Louis2025}, South Pole Telescope (SPT) \cite{Camphuis2026} and Simons Observatory (SO) \cite{SimonsObservatory2019}.

Underlying our ability to interpret these observations is the Einstein--Boltzmann (EB) solver, which tracks, to first order in perturbation theory and in a statistically homogeneous and isotropic background, the Einstein field equations that produce gravitational potentials coupled to the Boltzmann equations that govern the evolution of phase-space distributions of particles under those potentials, as described for example in synchronous gauge by \citet{Ma1995}. From the evolved perturbations one can construct theoretical matter and CMB power spectra for comparison with observations using the line-of-sight integration approach of \citet{Seljak1996}, or use these to initialize cosmological N-body simulations.

The Einstein--Boltzmann and subsequent line-of-sight integration equations are implemented in the widely used numerical codes \textsc{Camb} \cite{Lewis2000,Howlett2012} and \textsc{Class} \cite{Lesgourgues2011,Blas2011}. However these codes have several limitations.

\begin{itemize}
  \item \textbf{They are slow}, which makes it computationally taxing to do model comparison. For example, \citet{Ong2025}'s analysis of tensions between datasets (which involved fitting 8 different cosmological models to 39 different combinations of datasets each) took months on a 720 core high performance compute cluster.
  \item \textbf{They are not differentiable.} That is to say, these codes cannot efficiently compute how the power spectra change in response to a change in input cosmological parameters. Such derivatives are particularly important for exploring models with high-dimensional parameter or latent spaces, in which gradient-based samplers such as Hamiltonian Monte Carlo (HMC) \cite{Duane1987,Neal2011} are much more efficient than gradient-free samplers.
  \item \textbf{They are not easily modifiable.} Both codes rely heavily on various physical approximations, such as the tight-coupling approximation (TCA) which assumes photons and baryons behave as a single fluid at early times when the Thomson scattering rate is high. \textsc{Camb} in particular relies on the TCA to ensure its explicit ODE integrator can solve what would otherwise be a stiff system of equations. \textsc{Class} integrates with a stiff implicit solver, but requires the TCA to compute its initial conditions. However, such approximations must be carefully checked when modifying the underlying physics, including re-evaluating how and when they turn on.
\end{itemize}

\noindent Neural network emulators such as \textsc{CosmoPower} \cite{SpurioMancini2022,Piras2023,Bolliet2024} and \textsc{Capse.jl} \cite{Bonici2024} can alleviate computational cost and enable gradient-based inference, but they require re-training whenever the underlying model is changed. In contrast, a fast, differentiable and \textit{easily modifiable} Einstein--Boltzmann solver would unlock computationally efficient comparison across cosmological models. Indeed, such a solver could even be used to train emulators more efficiently, through batched evaluation and regularisation of the emulator using gradients supplied by auto-differentiation. We therefore also anticipate the solver to be useful for simulation-based inference (SBI) approaches \cite{Cranmer2020} and profile likelihoods.

Several recent codes address some of these limitations. \textsc{PyCosmo} \cite{Refregier2018,Moser2022} generates its solver from a symbolic form of the equations and integrates them implicitly with sparse Jacobians and no TCA. \textsc{Bolt.jl} \cite{Bolt2023} and \textsc{SymBoltz.jl} \cite{Sletmoen2026} are differentiable and also free of approximation schemes, and \textsc{abcmb} \cite{Zhou2026} is a differentiable \textsc{Jax} solver built from modular, extensible components. \textsc{gCamb} \cite{Storchi2025} offloaded the most expensive line-of-sight integration modules of \textsc{Camb} to the GPU.

In this paper, we build on the differentiable Einstein--Boltzmann solver \textsc{Disco-EB} of \citet{Hahn2024}. That work's initial emphasis was on the automatic differentiability that the \textsc{Jax} framework \cite{Bradbury2018} can provide: exact, machine-precision gradients
of any output with respect to the cosmological parameters, which are invaluable
for gradient-based samplers such as Hamiltonian Monte Carlo and for Fisher
forecasts that would otherwise rely on noisy finite differences. Its primary motivation was to enable differentiable initial conditions for non-linear N-body simulations (cf.~\cite{List2026}), a use case that requires only one cosmology
at a time and therefore does not exploit the massive parallelism of modern GPUs at the level of the EB solver. In this work we instead focus on the problem of Bayesian cosmological model comparison, in which it is beneficial to be able to fit large batches of cosmologies at a time in order to more speedily sample from a prior space or determine the posterior and Bayesian evidence, using probabilistic sampling algorithms such as nested sampling \cite{Skilling2004,Skilling2006} or sequential Monte Carlo \cite{DelMoral2006}. To this end, we describe several optimisations in section~\ref{sec:hardware_acceleration} that unlock the ability to batch Einstein--Boltzmann solves across the massively parallel cores of modern GPUs, as well as improvements in sections~\ref{sec:modular_structure} and~\ref{sec:dependency_tracing} that make it easier to implement and efficiently solve new cosmological models.

We also extend the code to the CMB angular power spectra through a new module called \textsc{Disco-CMB}, which allows us to fit CMB data, with or without late-time distance measurements, in the examples of section~\ref{sec:applications}. The addition of the CMB is particularly important because the CMB provides an anchor for the acoustic scale, breaks various degeneracies in late-time distance measurements and probes parameters that late-time distances cannot, such as the primordial power spectrum as well as the number of relativistic species and sum of neutrino masses.

The paper is organised as follows. Section~\ref{sec:implementation} outlines the key innovations of our new Einstein--Boltzmann and CMB solver. Section~\ref{sec:validation} validates the accuracy of its outputs against a high-precision run of \textsc{Class} and its speed on cost-equivalent hardware compared to both \textsc{Camb} and \textsc{Class}. In section~\ref{sec:applications} we demonstrate our new code's utility on a Bayesian model comparison problem, profile likelihood optimisation, and Fisher forecast analysis. Finally in Section~\ref{sec:conclusions} we conclude and set out future work.

\section{Implementation}
\label{sec:implementation}

In this section, we outline the key features of our updated differentiable Einstein--Boltzmann solver, \textsc{Disco-EB}, and our extension to the CMB in \textsc{Disco-CMB}. We start by describing the modular structure of the code in section~\ref{sec:modular_structure} and how the solver symbolically traces dependencies in section~\ref{sec:dependency_tracing}, followed by the hardware-acceleration techniques that enable efficient parallel computation on GPUs in sections~\ref{sec:hardware_acceleration} and~\ref{sec:sparse_jacobians}. Finally we discuss the methods used to reduce reliance on predefined integration grids in section~\ref{sec:grid_free}, and the batched implementation of CMB lensed and unlensed power spectra in section~\ref{sec:los_implementation}.

\subsection{Modular structure}
\label{sec:modular_structure}

Drawing inspiration from \textsc{Class} \cite{Lesgourgues2011,Blas2011} and \textsc{abcmb} \cite{Zhou2026}, we have designed our code around modular class-based components, each of which describes and implements the equations of a particular fluid species, interaction term, or gravitational metric. A component instance consists of the following attributes:
\begin{itemize}
  \item \emph{States}: the dynamical variables that the solver integrates, each with a specified initial condition.
  \item \emph{Parameters}: the cosmological parameters that the component introduces, which may differ within a batch of cosmologies.
  \item \emph{Settings}: compile-time constants, such as the multipole at which a Boltzmann hierarchy truncates, which are fixed amongst all cosmologies in a batch.
  \item \emph{Sums} across species, such as the mean density $\bar\rho$ of the Friedmann equation.
\end{itemize}

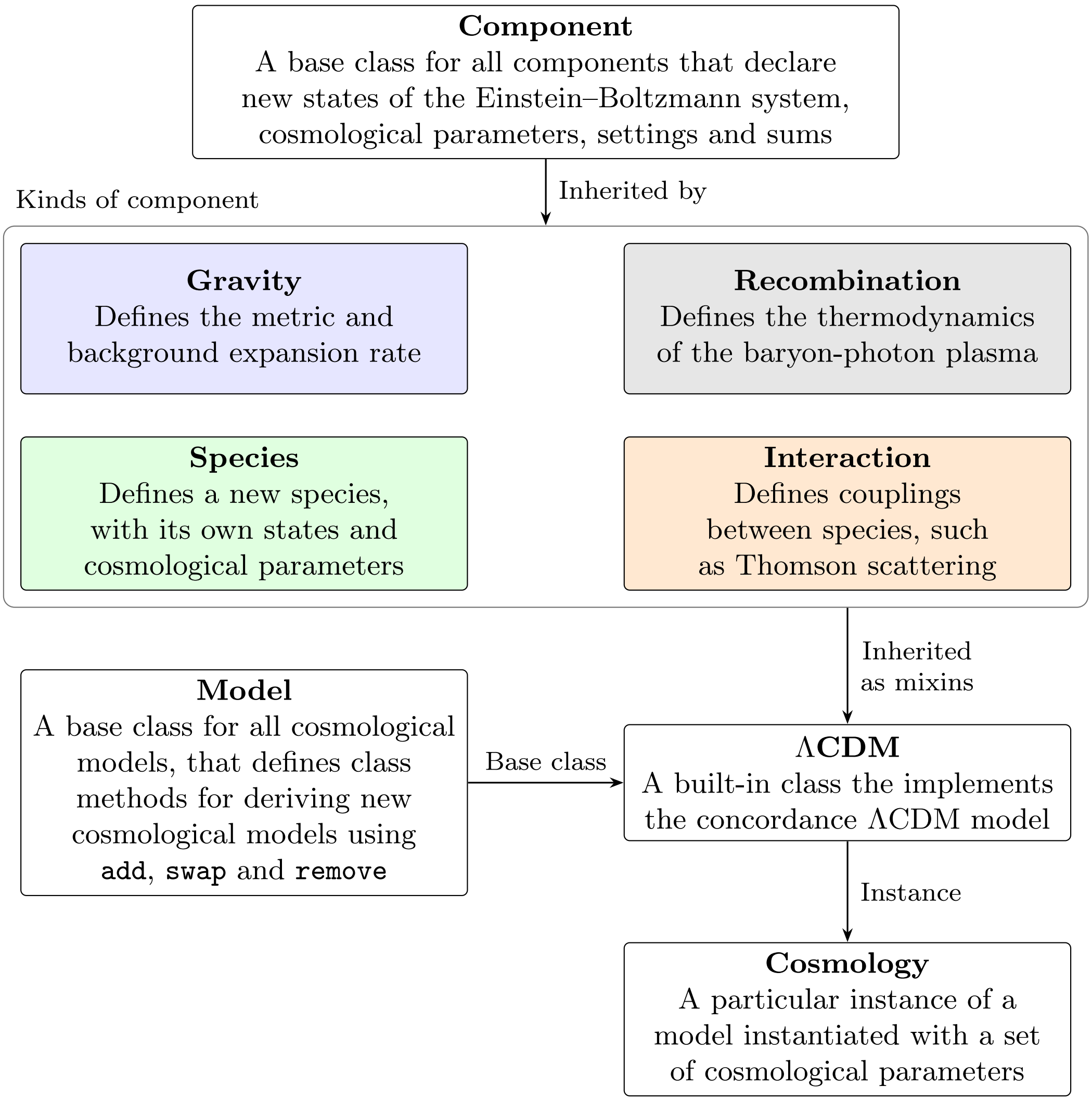
\begin{figure}[!t]
  \centering
  \begin{tikzpicture}[
      scale=1.18, transform shape,
      font=\footnotesize,
      comp/.style={draw, rounded corners=2pt, align=center, text width=4.6cm, minimum height=1.25cm, inner sep=3pt, execute at begin node={\hyphenpenalty=10000 \exhyphenpenalty=10000 }},
      base/.style={comp, fill=white},
      grav/.style={comp, fill=blue!10},
      spec/.style={comp, fill=green!12},
      inter/.style={comp, fill=orange!18},
      thermo/.style={comp, fill=black!10},
      kind/.style={minimum height=1.62cm},
      group/.style={draw, rounded corners=4pt, inner sep=6pt, black!55},
      flow/.style={-{Stealth[length=5pt]}, semithick},
      lab/.style={font=\scriptsize, align=center},
    ]
    \node[base, text width=7.4cm] (component) at (0, 7.75) {\textbf{Component}\\ A base class for all components that declare new states of the Einstein--Boltzmann system, cosmological parameters, settings and sums};
    \node[grav, kind]   (gravity) at (-3.25, 5.2) {\textbf{Gravity}\\ Defines the metric and background expansion rate};
    \node[spec, kind]   (species) at (-3.25, 3.1) {\textbf{Species}\\ Defines a new species, with its own states and cosmological parameters};
    \node[thermo, kind] (recombination) at ( 3.25, 5.2) {\textbf{Recombination}\\ Defines the thermodynamics of the baryon-photon plasma};
    \node[inter, kind]  (interaction) at ( 3.25, 3.1) {\textbf{Interaction}\\ Defines couplings between species, such as Thomson scattering};
    \node[group, fit=(gravity)(species)(recombination)(interaction)] (K) {};
    \node[lab, anchor=south west] at (K.north west) {Kinds of component};
    \node[base] (model) at (-3.25, 0.2) {\textbf{Model}\\ A base class  for all cosmological models, that defines class methods for deriving new cosmological models using \texttt{add}, \texttt{swap} and \texttt{remove}};
    \node[base] (lcdm)  at ( 3.25, 0.2) {\textbf{$\Lambda$CDM}\\ A built-in class the implements the concordance $\Lambda$CDM model};
    \node[base] (cosmo) at ( 3.25, -2.35) {\textbf{Cosmology}\\ A particular instance of a model instantiated with a set of cosmological parameters};
    \draw[flow] (component) -- node[right, lab] {Inherited by} (component |- K.north);
    \draw[flow] (interaction |- K.south) -- node[right, lab] {Inherited\\as mixins} (lcdm);
    \draw[flow] (model) -- node[above, lab] {Base class} (lcdm);
    \draw[flow] (lcdm) -- node[right, lab] {Instance} (cosmo);
  \end{tikzpicture}
  \caption{\label{fig:classes} An overview of the class structure of \textsc{Disco-EB}. There are four kinds of components: gravity, species, recombination, and interactions. Cosmological models inherit from a base Model class and any required components. Instantiating a model with a set of cosmological parameters produces cosmology objects, which the solver integrates.}
\end{figure}

Equations (such as the Continuity/Euler equations of a given species) are implemented as methods within each component. Methods with the \texttt{@derivative} decorator define a contribution to the conformal-time derivative of a state, and \texttt{@contributes} adds a method's value to one or more sums. Apart from \texttt{@derivative} methods, every method also provides the quantity it is named after, which other methods may read. These components may be combined via inheritance to form a complete cosmological model as illustrated in figure~\ref{fig:classes}, and new components may be added to implement new physics, as in listing~\ref{code:example_model}, which defines a new cosmological model by extending the $\Lambda$CDM model with a dark radiation species. The species inherits its equations from the built-in fluid component and adds a drag term to its Euler equation. The listing then instantiates the model with a set of cosmological parameters and solves the resulting system of equations.

\oneraggedpage\clearpage 
\begin{lstlisting}[caption={[An example of how to add a dark radiation species with drag to the built-in $\Lambda$CDM cosmological model and solve for the resulting perturbations]{An example of how to add a dark radiation species with drag to the built-in $\Lambda$CDM cosmological model and solve for the resulting perturbations. The new component inherits from the built-in \texttt{Fluid} component, which evolves the density contrast $\delta$ and the velocity divergence $\theta$ of a fluid with equation of state $w$ and sound speed $c_s^2$. It sets the defaults of both inherited parameters to those of radiation, $w = c_s^2 = \tfrac{1}{3}$, and introduces one new cosmological parameter, the drag rate $\gamma$. The method \texttt{radiation} adds the inherited background density to the radiation density that sets the adiabatic initial conditions. The \texttt{drag} method contributes $-\gamma\theta$ to the conformal-time derivative of $\theta$, in addition to the inherited Euler equation. The new state and parameters are prefixed with \texttt{dr} so they remain unique. The new model is then solved for two cosmologies, one without the new species and one with a physical density $\omega_{\rm dr} = 2\times10^{-6}$ and a drag rate $\gamma = 10^{-2}\,{\rm Mpc}^{-1}$.}}, label={code:example_model}]
import numpy as np
from jax.typing import ArrayLike
from discoeb import LCDM, solve_eb
from discoeb.components import Parameter, contributes, derivative
from discoeb.components.species import Fluid

class SelfDraggedDarkRadiation(Fluid):
    # new defaults for the inherited parameters
    w: ArrayLike = Parameter(1.0 / 3.0)
    cs2: ArrayLike = Parameter(1.0 / 3.0)
    # a new parameter: the drag rate in 1/Mpc
    gamma: ArrayLike = Parameter(0.0)

    # count the inherited density as radiation in the initial conditions
    @contributes("rho_radiation")
    def radiation(self, density):
        return density

    # add a drag to the inherited Euler equation
    @derivative("theta")
    def drag(self, theta, gamma):
        return -gamma * theta

# a name prefixes the generic states and parameters: dr_delta, dr_omega
LCDM_DR = LCDM.add(SelfDraggedDarkRadiation.named("dr"), name="LCDM+dr")

fiducial = LCDM_DR(
    omega_b=0.02239, omega_c=0.12, omega_de=0.3108, dr_omega=0.0,
    A_s=2.1e-9, n_s=0.966, T_cmb=2.7255, Y_He=0.2454, N_eff=3.046,
)
# cosmologies are immutable: replace returns a modified copy
cosmologies = [fiducial, fiducial.replace(dr_omega=2.0e-6, dr_gamma=1.0e-2)]

k = np.geomspace(1e-4, 1.0, 64)    # wavenumbers in 1/Mpc
a = np.geomspace(1e-6, 1.0, 100)   # scale factors, ending today

values = solve_eb(
    cosmologies, k, a,
    keep=("delta_c", "dr_delta", "dr_theta"),
)
# values.shape == (2, 3, 64, 100): (cosmology, quantity, k, a)
\end{lstlisting}

\oneraggedpage\pagebreak 

\subsection{Dependency tracing}
\label{sec:dependency_tracing}

\begin{figure}[tbp]
  \centering
  \begin{tikzpicture}[
      scale=1.18, transform shape,
      font=\footnotesize,
      comp/.style={draw, rounded corners=2pt, align=center, minimum width=2.1cm, minimum height=1.0cm, inner sep=2pt},
      grav/.style={comp, fill=blue!10},
      spec/.style={comp, fill=green!12},
      inter/.style={comp, fill=orange!18},
      thermo/.style={comp, fill=black!10},
      group/.style={draw, rounded corners=4pt, inner sep=6pt, black!55},
      flow/.style={-{Stealth[length=5pt]}, semithick},
      both/.style={{Stealth[length=5pt]}-{Stealth[length=5pt]}, semithick},
      lab/.style={font=\scriptsize, align=center},
    ]
    \node[grav] (bg)   at (-4.2, 5.4) {\textbf{Background}\\ $\mathcal{H}$};
    \node[grav] (curv) at (-1.4, 5.4) {\textbf{Curvature}\\ $K$};
    \node[grav] (met)  at ( 1.4, 5.4) {\textbf{Metric}\\ $\eta$,\ $h'$,\ $\alpha$};
    \node[grav] (ic)   at ( 4.2, 5.4) {\textbf{Adiabatic mode}\\ initial conditions};
    \node[group, fit=(bg)(ic)] (G) {};
    \node[lab, anchor=south west] at (G.north west) {Gravity and initial conditions};
    \node[spec] (lam) at (-4.6, 0) {\textbf{Dark energy}\\ $\Lambda$};
    \node[spec] (cdm) at (-2.3, 0) {\textbf{CDM}\\ $\delta_c$};
    \node[spec] (bar) at ( 0.0, 0) {\textbf{Baryons}\\ $\delta_b$,\ $v_b$};
    \node[spec] (pho) at ( 2.3, 0) {\textbf{Photons}\\ $\Theta_\ell$,\ $E_\ell$};
    \node[spec] (neu) at ( 4.6, 0) {\textbf{Neutrinos}\\ $\mathcal{N}_\ell$};
    \node[group, fit=(lam)(neu)] (S) {};
    \node[lab, anchor=north east] at (S.south east) {Species};
    \node[thermo, minimum width=3.2cm] (rec) at (-2.3, 2.7) {\textbf{Recombination}\\ $\tau$,\ $\kappa$,\ $x_{\rm H}$,\ $x_{\rm He}$,\ $T_m$};
    \node[inter, minimum width=2.4cm]  (thom) at (1.4, 2.7) {\textbf{Thomson}\\ \textbf{scattering}};
    \draw[flow] (-3.4,0 |- G.south) -- node[left, lab] {$\mathcal{H}$} (-3.4,0 |- rec.north);
    \draw[flow] (-0.85,0 |- rec.south) -- node[left, lab] {$c_s^2$} (-0.85,0 |- bar.north);
    \draw[flow] (rec) -- node[above, lab] {$\dot\kappa$} (thom);
    \draw[both] (0.5,0 |- thom.south) -- node[right, lab] {drag} (0.5,0 |- bar.north);
    \draw[both] (2.0,0 |- thom.south) -- node[right, lab] {$\Pi$} (2.0,0 |- pho.north);
    \draw[flow] (3.2,0 |- S.north) -- (3.2,0 |- G.south)
    node[midway, right, lab, align=left] {$\bar\rho$,\ $\bar p$,\ $\delta\rho$,\\ $(\bar\rho+\bar p)\theta$,\ $(\bar\rho+\bar p)\sigma$};
    \draw[flow] (-4.7,0 |- G.south) -- (-4.7,0 |- S.north)
    node[midway, left, lab, align=right] {$\mathcal{H}$,\ $h'$,\ $\alpha$};
  \end{tikzpicture}
  \caption{\label{fig:components} An overview of the components of the $\Lambda$CDM model built into \textsc{Disco-EB} and the dependencies between them. The species contribute to sums that the gravity components depend on, and in return the species components depend on the background expansion rate and metric. The adiabatic mode sets the initial conditions from the matter, radiation and free-streaming densities. The recombination component depends on the background expansion rate and computes the opacity $\dot\kappa$ and the baryon sound speed $c_s^2$. Thomson scattering couples the baryons to the photons.}
\end{figure}
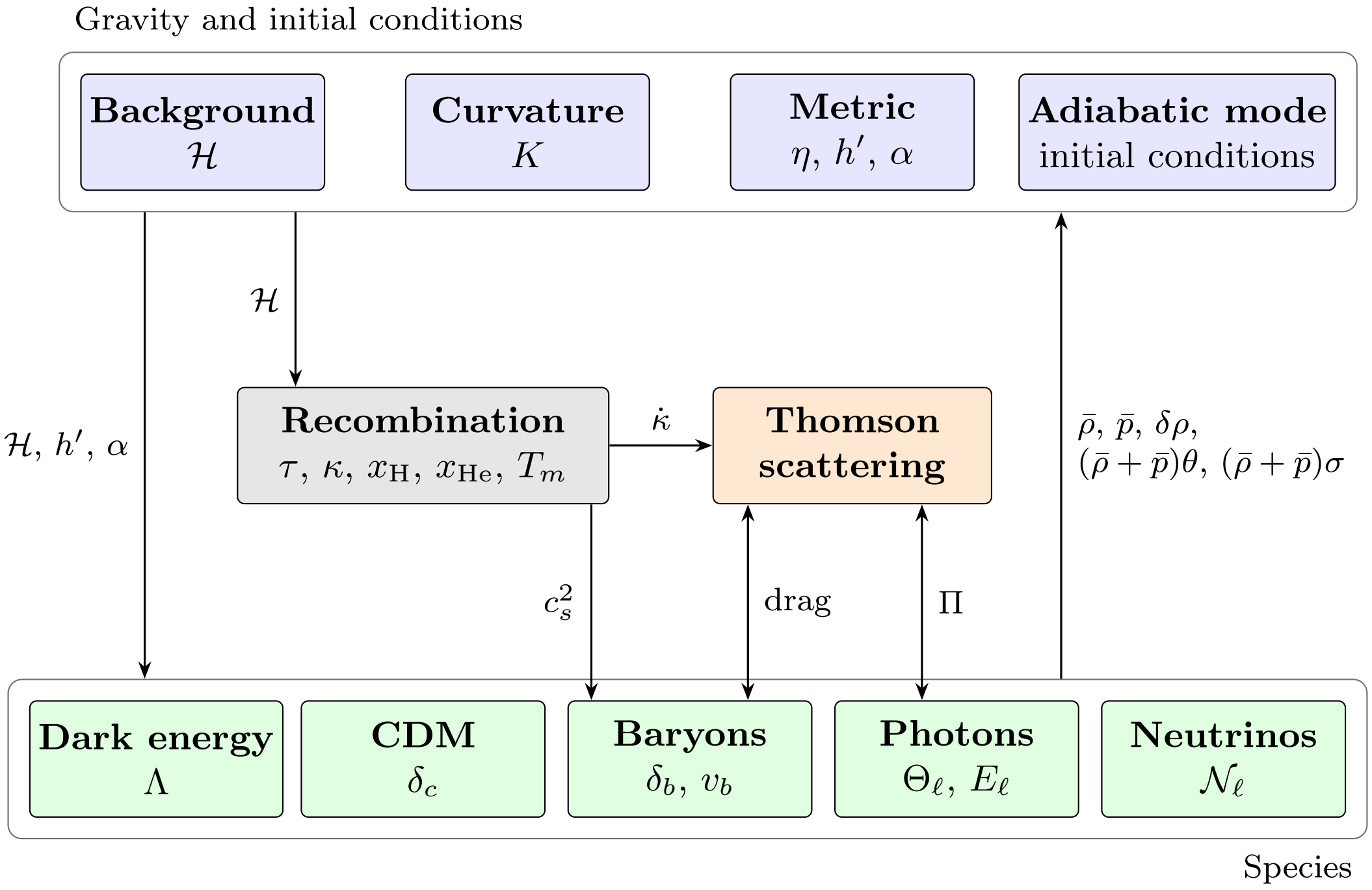

When implementing a new component, the user does not need to worry about which equations depend on which other equations, or how they depend on time or wavenumber, which can be quite complex, as illustrated in Figure~\ref{fig:components} for the $\Lambda$CDM model. At compile time, the solver symbolically traces the dependency graph of all methods, and generates a single optimised right-hand-side function that evaluates the derivatives of all states in dependency order. This allows the user to focus on implementing the physics of their new component, without having to worry about the details of how it interacts with the rest of the system.

\begin{figure}[tbp]
  \centering
  \begin{tikzpicture}[
      y=1.14cm,
      font=\small,
      chip/.style={draw, rounded corners=2pt, minimum width=1.0cm, minimum height=0.55cm, inner sep=2pt},
      grav/.style={chip, fill=blue!10},
      spec/.style={chip, fill=green!12},
      inter/.style={chip, fill=orange!18},
      thermo/.style={chip, fill=black!10},
      pub/.style={line width=1.2pt},
      tier/.style={draw, rounded corners=4pt, black!55, minimum width=15.0cm, minimum height=2.9cm},
      head/.style={align=left, anchor=west, text width=4.4cm},
      lab/.style={font=\footnotesize},
      flow/.style={-{Stealth[length=5pt]}, semithick},
    ]
    \node[tier] (T1) at (0, 6.6) {};
    \node[tier] (T2) at (0, 3.3) {};
    \node[tier] (T3) at (0, 0.0) {};
    \node[head] at (-7.3, 6.6) {\textbf{Parameters}\\[5pt] $q(\theta)$\\[5pt] Evaluated once\\ per cosmology};
    \node[head] at (-7.3, 3.3) {\textbf{Background}\\[5pt] $q(\theta, a)$\\[5pt] Integrated once\\ per cosmology};
    \node[head] at (-7.3, 0.0) {\textbf{Perturbations}\\[5pt] $q(\theta, a, k)$\\[5pt] Integrated once per\\ cosmology and wave mode};
    \begin{scope}[xshift=0.5cm]
      \foreach \y in {6.6, 3.3, 0.0} {
        \node[lab, anchor=east] at (-1.75, \y+0.45) {states};
        \node[lab, anchor=east] at (-1.75, \y-0.45) {quantities};
      }
      \node[lab, anchor=west] at (-1.6, 7.05) {none};
      \node[grav]   at (-1.0, 6.15) {$K$};
      \node[spec]   at ( 0.15, 6.15) {$\omega_\gamma$};
      \node[spec]   at ( 1.3, 6.15) {$\omega_\nu$};
      \node[thermo] at ( 2.45, 6.15) {$f_{\rm He}$};
      \node[thermo] at ( 3.6, 6.15) {$n_{{\rm H},0}$};
      \node[thermo, pub] at (-1.0, 3.75) {$\tau$};
      \node[thermo] at ( 0.15, 3.75) {$\kappa$};
      \node[thermo] at ( 1.3, 3.75) {$x_{\rm H}$};
      \node[thermo] at ( 2.45, 3.75) {$x_{\rm He}$};
      \node[thermo] at ( 3.6, 3.75) {$T_m$};
      \node[grav]   at (-1.0, 2.85) {$\mathcal{H}$};
      \node[spec]   at ( 0.15, 2.85) {$\bar\rho_i$};
      \node[spec]   at ( 1.3, 2.85) {$\bar p_i$};
      \node[thermo] at ( 2.45, 2.85) {$x_e$};
      \node[thermo, pub] at ( 3.6, 2.85) {$\dot\kappa$};
      \node[thermo, pub] at ( 4.75, 2.85) {$c_s^2$};
      \node[grav]   at (-1.0, 0.45) {$\eta$};
      \node[spec]   at ( 0.15, 0.45) {$\delta_c$};
      \node[spec]   at ( 1.3, 0.45) {$\delta_b$};
      \node[spec]   at ( 2.45, 0.45) {$v_b$};
      \node[spec]   at ( 3.6, 0.45) {$\Theta_\ell$};
      \node[spec]   at ( 4.75, 0.45) {$E_\ell$};
      \node[spec]   at ( 5.9, 0.45) {$\mathcal{N}_\ell$};
      \node[grav]   at (-1.0, -0.45) {$h'$};
      \node[grav]   at ( 0.15, -0.45) {$\alpha$};
      \node[spec, minimum width=4.45cm] at ( 3.025, -0.45) {$\delta\rho$,\ $(\bar\rho+\bar p)\theta$,\ $(\bar\rho+\bar p)\sigma$};
      \node[inter]  at ( 5.9, -0.45) {$\Pi$};
    \end{scope}
    \node[lab] (theta) at (0, 8.5) {Cosmological parameters $\theta$};
    \draw[flow] (theta) -- (T1.north);
    \draw[flow] (T1.south) -- node[right, lab] {Parameters $p$, e.g.\ the derived $\omega_\gamma(T_{\rm CMB})$} (T2.north);
    \draw[flow] (T2.south) -- node[right, lab] {Parameters $p$ and intermediate variables $\tau$, $\dot\kappa$, $c_s^2$} (T3.north);
  \end{tikzpicture}
  \caption{\label{fig:tiers} The three blocks into which symbolic tracing sorts the equations of the $\Lambda$CDM model of figure~\ref{fig:components} by what they depend on. A ``state'' describes a variable that is explicitly integrated in the solver, while a ``quantity'' is a variable derived from the state at every step. Quantities that depend only on the cosmological parameters $\theta$ are evaluated once per cosmology. States whose derivatives depend on cosmological parameters $\theta$ and the scale factor $a$ are integrated once per cosmology in the background block. The remaining states depend on the wavenumber $k$ and are integrated per-cosmology and wavenumber in the perturbation block.}
\end{figure}
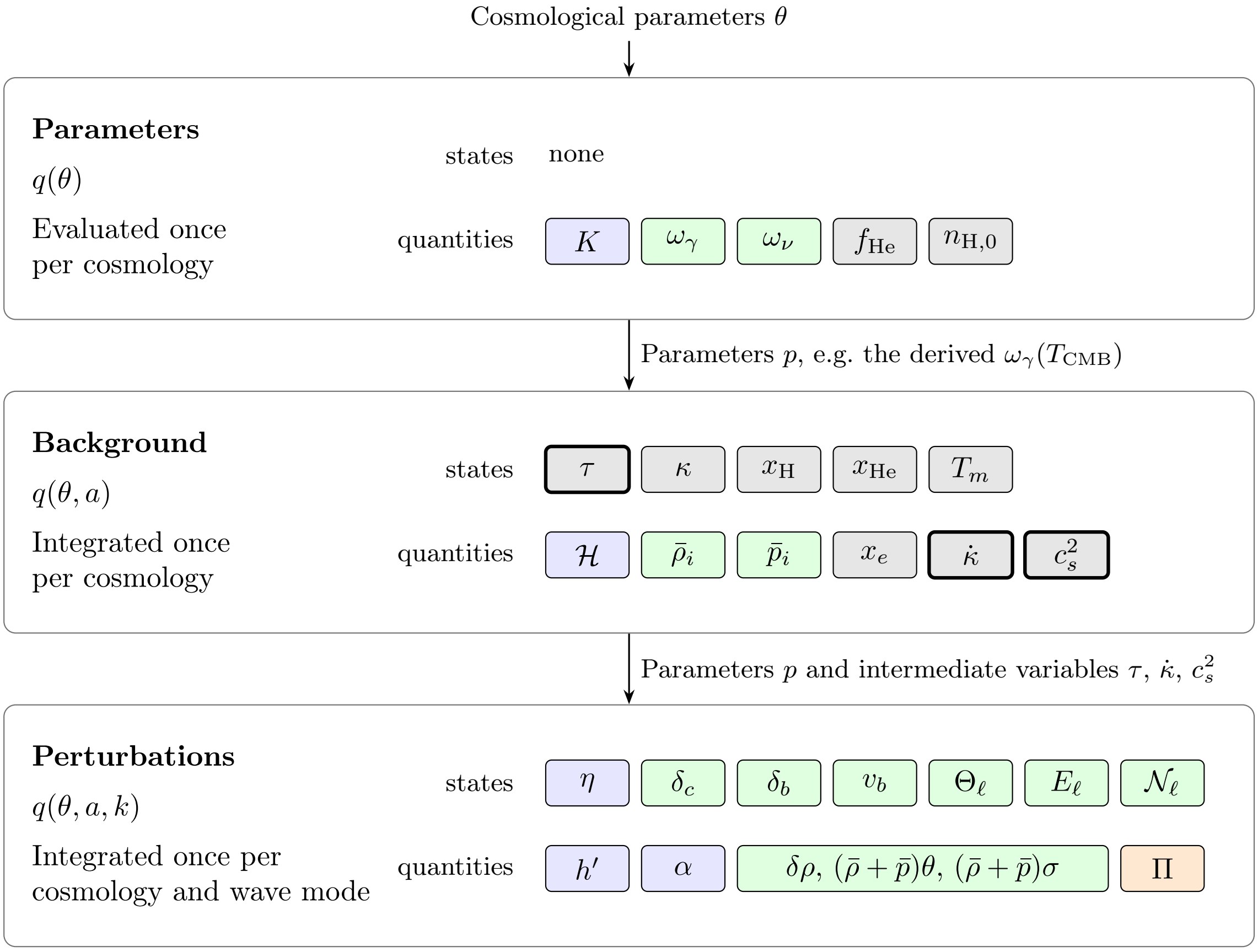

As in \textsc{SymBoltz.jl} \cite{Sletmoen2026}, the solver will split out equations that depend only on cosmological parameters, from equations that depend on time, from equations that depend also on wavenumber, to optimise the computational workload: the parameter-only equations can be evaluated once per cosmology prior to integration, the time-dependent equations are integrated once per cosmology, and the wavenumber-dependent equations are integrated once per cosmology and wavenumber. This makes it particularly trivial to implement new components with equations that depend only in part on wavenumber or time, such as models of perturbative recombination. Figure~\ref{fig:tiers} summarises how the dependencies of the $\Lambda$CDM model in Figure~\ref{fig:components} are sorted. The in-built equations follow the formalism of \citet{Ma1995}, and the solver can be used to integrate any model that can be expressed in the same form, including models with additional species, interactions, or modified gravity.

\pagebreak[5]
Whilst derivatives are written with respect to conformal time, the solver integrates in the scale factor $a$ by dividing every conformal time derivative by $a' = a\mathcal{H}$. This avoids the need for a preliminary background integration to determine the conformal time today $\tau_0$, the end point of the integration. Instead, the integration always proceeds from an initial scale factor to the scale factor today, which is $a = 1$ by definition. This also allows us to integrate the background and perturbation systems simultaneously alongside one another. If the perturbation equations ever step ahead of the background, the perturbation solver waits until the following time step of the background solver is complete, and then interpolates the background variables onto the perturbation time step using a cubic spline. This avoids the overhead that comes with processing the background and perturbation systems sequentially as \textsc{Camb} and \textsc{Class} do. The results of the integration are returned as a set of scale factor and wavenumber-dependent overdensities, velocity divergences and relativistic multipoles that can be used to compute observables such as the matter and CMB power spectra, as discussed further in section~\ref{sec:los_implementation}.

\subsection{Hardware acceleration}
\label{sec:hardware_acceleration}

Traditional codes like \textsc{Camb} and \textsc{Class} were designed in an era when CPUs were the dominant computing resource. However, modern CPUs have plateaued in clock speed, which has led to a shift towards parallel computing, where multiple cores work together to solve a problem. In particular, graphics processing units (GPUs) have emerged as a powerful tool for scientific computing due to their ability to execute many calculations simultaneously across thousands of cores designed to perform arithmetic operations. A desktop GPU such as an NVIDIA RTX 4070 SUPER with 7\,168 single-precision cores can be purchased and powered at a roughly equivalent retail price and power consumption to a 16-core AMD Ryzen 9 7950X CPU, which has only 16 cores running 32 simultaneous threads. Accounting for differences in clock speed, that works out at around 25$\times$ higher single-precision throughput for the 4070 SUPER. Such throughput does not come for free however: GPUs typically have a smaller amount of cache memory per core, the fastest caches are not shared amongst all cores, and the cores cannot operate entirely independently of one another. Rather, groups of 32 threads (known as \textit{warps}) are designed to execute identical instructions in lockstep, but may do so on different data in order to parallelise the workload. Branching logic within those warps can therefore lead to divergent execution paths which can rapidly degrade performance as different instructions must be executed in serial, leaving some cores idle.

Fortunately, the integration of the Einstein--Boltzmann system is well suited to hardware acceleration: after linearising and Fourier transforming, the perturbation equations decouple into a system of low-dimensional ($D < 100$) linear ordinary differential equations (ODEs), one per Fourier mode:
\begin{equation}
  \label{eq:ensemble}
  \frac{\mathrm{d}\mathbf{y}_{jk}}{\mathrm{d}\tau}
  = \mathbf{M}(\tau;\,k,\mathbf{p}_j)\,\mathbf{y}_{jk}\,,
  \qquad
  \mathbf{y}_{jk}(\tau_{\rm start}) = \mathbf{y}_{\rm ini}(k,\mathbf{p}_j)\,.
\end{equation}
Here $\mathbf{y}_{jk} = (\eta,\,\delta_c,\,\delta_b,\,\theta_b,\,F_0,\ldots,F_{\ell_{\rm max}},\,E_{2},\ldots,E_{\ell_{\rm max}},\,N_0,\ldots,N_{\ell_{\rm max}})^\top$ collects the metric, fluid and multipole perturbations of wavenumber $k$ in cosmology $j$ with parameters $\mathbf{p}_j$. Linearisation discards products of perturbations, so the matrix $\mathbf{M}$ depends only on $\tau$ and not on~$\mathbf{y}$. The Fourier transform replaces each spatial gradient by $i\vec{k}$, so no entry of $\mathbf{M}$ couples two different wavenumbers. A typical run evolves hundreds of such Fourier modes simultaneously, and Bayesian parameter inference often requires the forward model to be evaluated repeatedly for many cosmologies at once. The resulting $N_k \times N_p$ ODEs are structurally identical, differing only in their initial conditions and parameters, and can easily saturate the thousands of cores of a modern GPU. Their low dimensionality means they are not bottlenecked by the small GPU core cache size, and their independence means the GPU cores do not have to communicate with one another via slow, shared caches.

Existing GPU-accelerated ODE solvers in the Python ecosystem, such as \textsc{Diffrax} \cite{Kidger2022} and \textsc{torchdiffeq} \cite{Chen2018}, were not designed with large ensembles of low-dimensional ODEs in mind. Rather, they are optimised for small ensembles of high-dimensional ODEs and SDEs, such as in neural ODEs and generative diffusion models. We have therefore built our own GPU-accelerated ODE solvers that are optimised for the low-dimensional, large ensemble nature of the Einstein--Boltzmann system, whose technical detail is described in a companion paper \cite{Berry2026}. The solvers are implemented in the \textsc{modax} package and made available on GitHub and PyPI. We draw on prior work in the Julia ecosystem, \textsc{DiffEqGPU.jl} \cite{Utkarsh2024}, which similarly targets large ensembles of low-dimensional ODEs.

\begin{figure}[!tb]
  \centering
  \begin{tikzpicture}[
      font=\small,
      chip/.style={draw, rounded corners=2pt, minimum width=0.95cm, minimum height=0.55cm, inner sep=2pt},
      tier/.style={draw, rounded corners=4pt, black!55},
      head/.style={anchor=west},
      block/.style={draw, dashed, rounded corners=3pt, black!55, inner sep=4pt},
      pub/.style={draw, line width=1.2pt, rounded corners=3pt, inner sep=4pt},
      comp/.style={draw, rounded corners=2pt, align=center, text width=3.05cm, inner sep=5pt},
      lab/.style={font=\footnotesize},
      flow/.style={-{Stealth[length=5pt]}, semithick},
    ]
    \def\rows{0/{$\mathbf{p}_1$}/blue/35/20/10, 1/{$\mathbf{p}_2$}/green/42/24/12, 2/{$\mathbf{p}_{N_p}$}/orange/63/36/18}
    \node[tier, minimum width=6.0cm, minimum height=3.8cm, anchor=north west] (eqs) at (0,1.75) {};
    \node at (eqs.center |- 0,1.35) {\textbf{Einstein--Boltzmann systems}};
    \node[lab] at (3.0,0.8) {$\mathrm{d}\mathbf{y}_{jk}/\mathrm{d}\tau = \mathbf{M}(\tau; k, \mathbf{p}_j)\,\mathbf{y}_{jk}$};
    \foreach \r/\c/\h/\a/\b/\d in \rows {
      \node[lab, anchor=east] at (1.65,0.1-0.68*\r) {\c};
      \node[chip, fill=\h!\a] at (2.3,0.1-0.68*\r) {$k_1$};
      \node[chip, fill=\h!\b] at (3.5,0.1-0.68*\r) {$k_2$};
      \node[chip, fill=\h!\d] at (4.7,0.1-0.68*\r) {$k_{N_k}$};
    }
    \node[tier, minimum width=4.9cm, minimum height=3.8cm, anchor=north west] (gpu) at (6.55,1.75) {};
    \node at (gpu.center |- 0,1.35) {\textbf{GPU cores}};
    \foreach \r/\c/\h/\a/\b/\d in \rows {
      \node[chip, fill=\h!\a] (th-\r-0) at (7.6,0.1-0.68*\r) {$k_1$};
      \node[chip, fill=\h!\b] (th-\r-1) at (9.0,0.1-0.68*\r) {$k_2$};
      \node[chip, fill=\h!\d] (th-\r-2) at (10.4,0.1-0.68*\r) {$k_{N_k}$};
    }
    \foreach \q/\x/\n in {0/7.6/1, 1/9.0/2, 2/10.4/N_k} {
      \node[block, fit=(th-0-\q)(th-2-\q)] {};
      \node[lab] at (\x,0.8) {block $\n$};
    }
    \node[pub, fit=(th-1-0)(th-1-2)] (row) {};
    \node[comp, fill=green!12, anchor=west] (spectrum) at (12.0,-0.58) {\textbf{Power spectrum}\\[2pt] Collect $\mathbf{y}_{2k}$ for all $k$\\[2pt] $\Rightarrow P_m(k \mid \mathbf{p}_2)$};
    \draw[flow] (eqs.east |- row) -- (gpu.west |- row);
    \draw[flow] (row.east) -- (spectrum.west |- row);
  \end{tikzpicture}
  \caption{\label{fig:gpu_mapping} Mapping the Einstein--Boltzmann perturbations onto the GPU. Wave modes and cosmologies are independent, so every pair $(\mathbf{p}_j, k)$ forms one ODE trajectory and is integrated on a single GPU thread. Thousands of trajectories run concurrently, grouped into GPU blocks by wave mode to limit thread divergence. The solver then collects the modes of each cosmology from across the GPU's blocks to reconstruct its matter power spectrum and other observables.}
\end{figure}
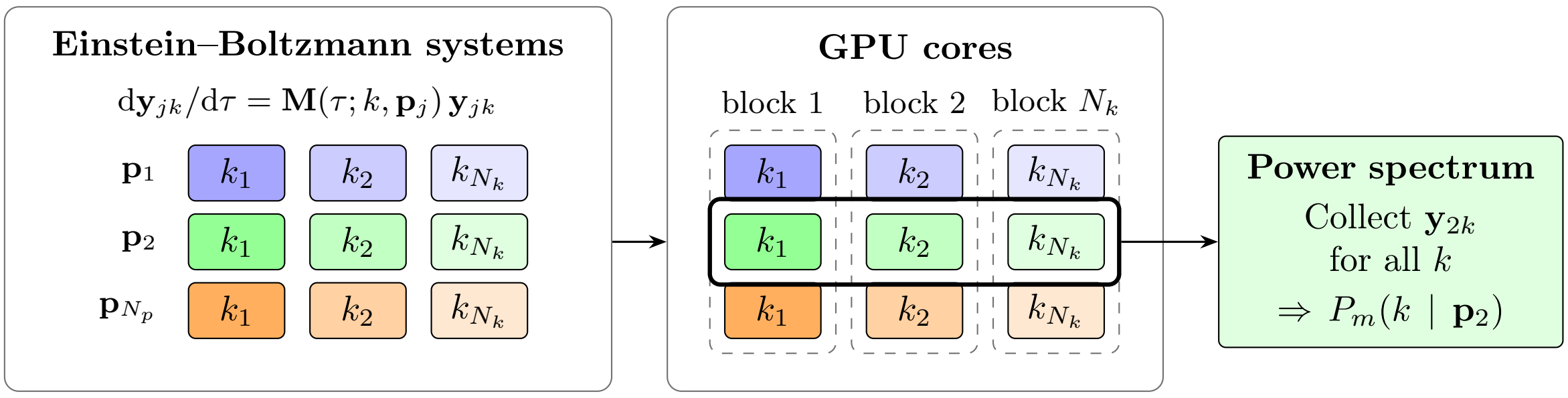

\pagebreak[10]
In particular, we make use of \textsc{modax}'s Rodas5P method \cite{Steinebach2023}, whose fixed work per step is beneficial on GPUs which penalise divergent branches. As an implicit integrator it also removes the need for the tight-coupling approximation (TCA) that \textsc{Camb} requires to solve an otherwise stiff system with an explicit integrator, and that \textsc{Class} requires to set initial conditions. To further avoid divergent branches, we try to group similar Fourier modes together into the same warp, as similar Fourier modes typically evolve along similar trajectories and take a similar number of steps to solve. This minimises the amount of wasted compute time that occurs when some Fourier modes in a warp are solved early and must wait for the slowest mode to finish before moving onto the next batch of modes. Figure~\ref{fig:gpu_mapping} illustrates how these trajectories are mapped onto GPU cores. The entire system is solved in single-precision to take advantage of the higher single-precision throughput of consumer GPUs, which is sufficient given the default tolerances of the solver are orders of magnitude larger than the roundoff error introduced by single-precision arithmetic.

\subsection{Sparse Jacobians}
\label{sec:sparse_jacobians}

\enlargethispage*{1\baselineskip}
Solving the Einstein--Boltzmann system with an implicit integrator like Rodas5P requires computing and factorising the Jacobian $\mathcal{J} = df/d\mathbf{y}$ of each Einstein--Boltzmann system at every step of each Fourier mode. This can be computationally complex given factorisation scales as $\mathcal{O}(D^3)$ with the number of states $D$. Fortunately, the Einstein--Boltzmann system is usually sparse: whilst matter species interact through gravity and the photon dipole couples to baryons via Thomson scattering, higher multipoles of the relativistic species' Boltzmann hierarchies only couple to their nearest neighbours. Particularly when solving a system with multiple massive neutrinos, each of whose momentum bins follows its own Boltzmann hierarchy, this can quickly lead to a large number of states with a very high sparsity fraction: three massive neutrinos with three momentum bins each increases the number of states roughly four-fold and the cost of factorisation by 64. However, the number of non-zeros also only increases by a factor of around four, so if we can efficiently exploit this sparsity, we can reduce the cost of factorisation by a factor of around 16.

\textsc{PyCosmo} \cite{Refregier2018,Moser2022} first exploited this sparsity by generating optimised linear algebra code from a symbolic form of the equations. \textsc{Disco-EB} instead uses the same symbolic dependency tracing techniques outlined in Section~\ref{sec:dependency_tracing} to automatically determine which inputs of the system affect which outputs, the so-called sparsity pattern. This pattern is exact wherever the equations are free of branches on the state, and is otherwise a superset.

Once the pattern is known, the underlying \textsc{modax} solver uses it to both reduce the number of Jacobian vector products needed to compute the Jacobian, and to compile efficient sparse LU factorisation and triangular solve routines that are optimised for the system at hand using \textsc{Numba-CUDA-MLIR} \cite{Lam2015}, as opposed to the generic routines available in \textsc{Jax} and \textsc{CUDA} \cite{NVIDIACUDA}. We do this using a greedy colouring algorithm \cite{Curtis1974,Coleman1983,Gebremedhin2005} and a fill-in reducing approximate minimum degree (AMD) ordering \cite{Amestoy1996} that permutes the Jacobian into a form that minimises the number of non-zeros in the resulting $L$ and $U$ factors. Everything is written into sparse data buffers that hold only the non-zero entries of the Jacobian and its factors, rather than the $D^2$ entries of a dense matrix, which also greatly reduces the fast memory cache footprint of the solver. This allows us to overlap the computation of many more trajectories concurrently on the GPU, which helps to reduce memory access latencies. The resulting sparsity pattern for the $\Lambda$CDM model is illustrated in figure~\ref{fig:sparsity} and further technical details are described in appendix A of the companion paper \citet{Berry2026}.

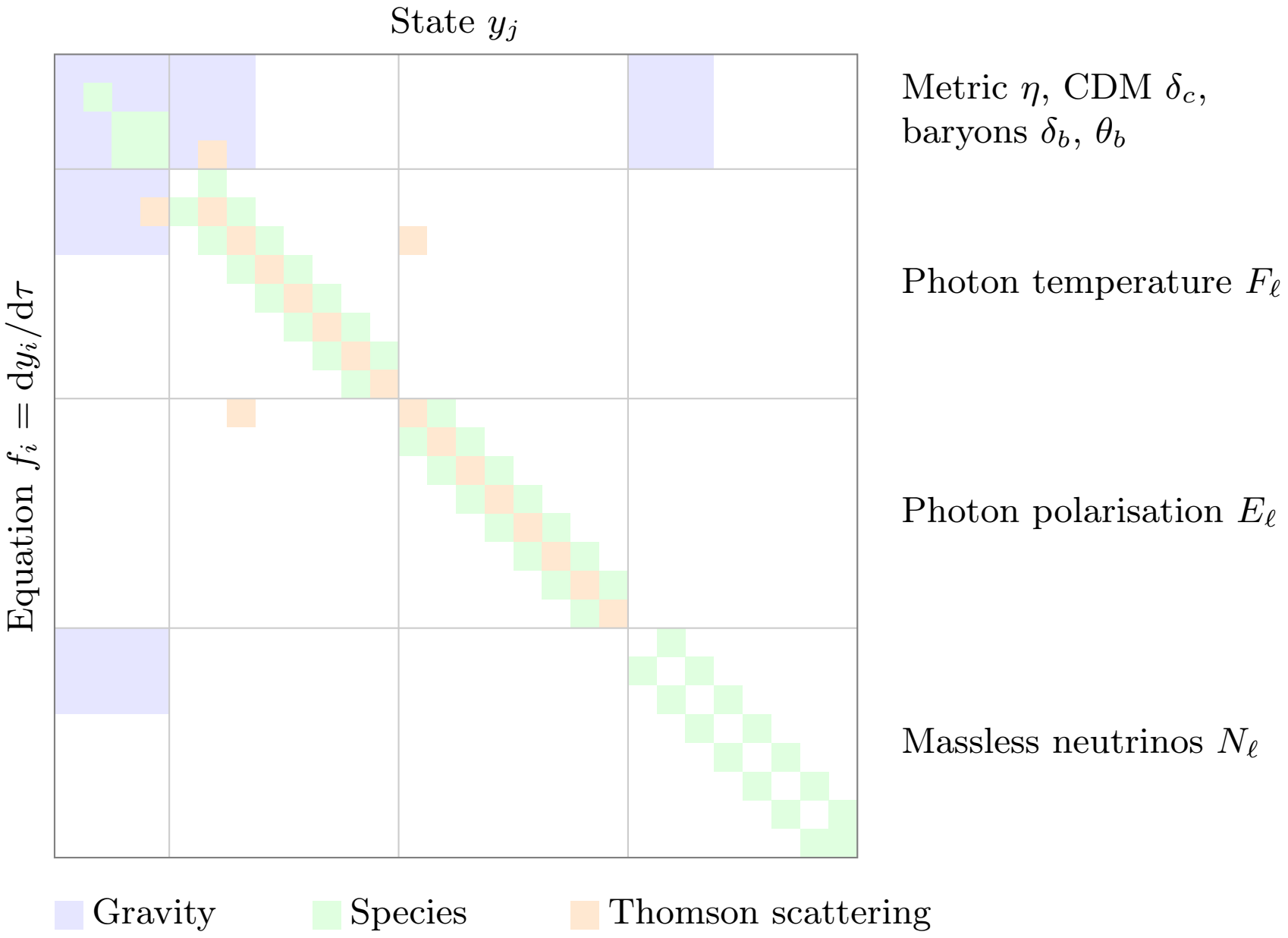
\begin{figure}[!tb]
  \centering
  \begin{tikzpicture}[x=0.25cm, y=-0.25cm, font=\footnotesize]
    \colorlet{gravcell}{blue!10}
    \colorlet{speccell}{green!12}
    \colorlet{intercell}{orange!18}
    \def\cell#1#2#3{\fill[#3] (#2,#1) rectangle ++(1,1);}
    \foreach \i in {0,...,3} {\foreach \j in {0,...,3} {\cell{\i}{\j}{gravcell}}}
    \cell{1}{1}{speccell}
    \foreach \i in {2,3} {\foreach \j in {2,3} {\cell{\i}{\j}{speccell}}}
    \foreach \s in {4,20} {\foreach \l in {0,1,2} {\foreach \b in {0,...,3} {\cell{\b}{\s+\l}{gravcell}\cell{\s+\l}{\b}{gravcell}}}}
    \foreach \s/\last in {4/11, 12/19, 20/27} {
      \foreach \i in {\s,...,\last} {
        \ifnum\i<\last \cell{\i}{\i+1}{speccell}\cell{\i+1}{\i}{speccell}\fi
      }
    }
    \cell{27}{27}{speccell}
    \foreach \i in {5,...,19} {\cell{\i}{\i}{intercell}}
    \cell{3}{5}{intercell}\cell{5}{3}{intercell}
    \cell{6}{12}{intercell}\cell{12}{6}{intercell}
    \foreach \s in {4,12,20} {
      \draw[black!20, thin] (\s,0) -- (\s,28);
      \draw[black!20, thin] (0,\s) -- (28,\s);
    }
    \draw[black!50, thin] (0,0) rectangle (28,28);
    \node[anchor=west, align=left] at (29,2) {Metric $\eta$, CDM $\delta_c$,\\baryons $\delta_b$, $\theta_b$};
    \node[anchor=west] at (29,8) {Photon temperature $F_\ell$};
    \node[anchor=west] at (29,16) {Photon polarisation $E_\ell$};
    \node[anchor=west] at (29,24) {Massless neutrinos $N_\ell$};
    \node[anchor=south, inner sep=3pt] at (14,0) {State $y_j$};
    \node[anchor=south, rotate=90, inner sep=3pt] at (0,14) {Equation $f_i = \mathrm{d}y_i/\mathrm{d}\tau$};
    \foreach \c/\t/\x in {gravcell/Gravity/0, speccell/Species/9, intercell/Thomson scattering/18} {
      \fill[\c] (\x,29.5) rectangle ++(1,1);
      \node[anchor=west, inner sep=2pt] at (\x+1,30) {\t};
    }
  \end{tikzpicture}
  \caption{\label{fig:sparsity} Schematic sparsity pattern of the Jacobian $\partial f/\partial \mathbf{y}$ for the built-in $\Lambda$CDM model, with each hierarchy truncated after only eight multipoles for clarity. Couplings between states are marked by coloured blocks. Gravity ties the metric, the fluids and the lowest multipoles of the photon temperature and neutrino hierarchies together. Free streaming couples each multipole of a species to its nearest neighbours. Thomson scattering couples the photon dipole to the baryon velocity and the temperature quadrupole to the polarisation, and damps every higher photon multipole on the diagonal. At the default truncation $\ell_{\rm max} = 15$ the system has 50 states and 173 non-zero entries, resulting in a 93\% sparsity fraction.}
\end{figure}

\subsection{Grid-free integration}
\label{sec:grid_free}

Integrating the Einstein--Boltzmann system and solving for the matter and CMB power spectra typically requires defining a variety of grids over which integrations take place. For example, upfront we must define a grid of wavenumbers $k$ to compute perturbations for, along with a list of times or scale factors $a$ at which to evaluate the results. These grids must be chosen with care to ensure that the results capture all relevant physical features.

Additionally, traditional codes like \textsc{Camb} and \textsc{Class} require the user to define separate grids of times over which to evaluate the background expansion and thermal recombination sub-systems, over which the perturbation system will interpolate. These are typically chosen to be very dense to ensure that any transient behaviour in the background and thermal history is accurately captured. However, the density of those grids is difficult to choose upfront when modifying the underlying physics, and are often inefficiently dense for very smoothly varying trajectories. Instead, in \textsc{Disco-EB} we do not specify intermediate grids for the background and recombination block. Rather, we integrate the solution adaptively and save the necessary variables at all step times. This ensures the resulting grid is just dense enough to capture the behaviour of the system up to the given tolerance, and avoids the need for the user to choose a grid upfront.

\subsection{Batched line-of-sight projection}
\label{sec:los_implementation}

We extend the \textsc{Disco-EB} Einstein--Boltzmann solver with a new package for efficient batched line-of-sight projection, \textsc{Disco-CMB}. It is impractical to fold the line-of-sight projection $\Theta_\ell(k) = \int_0^{\tau_0} \mathrm{d}\tau\, S(k,\tau)\, j_\ell[k(\tau_0-\tau)]$ into the perturbation solve, as the projection kernel $j_\ell[k(\tau_0-\tau)]$ is a highly oscillatory function of $\tau$ and $k$. Resolving those oscillations requires far finer sampling
than the smooth source function itself so combining the two would force the ODE solver to sample a much denser grid than is necessary. Instead, like \textsc{Class} and \textsc{Camb},
we evolve the perturbations on an economical grid, reconstruct the source
functions, and only then super-sample for the projection.

In \textsc{Disco-CMB}, the source functions themselves are computed during the solve, to remove the need to save the entire perturbation history to memory, which could rapidly exhaust the limited DRAM of a GPU, followed by a separate line-of-sight projection step. \textsc{Class} and \textsc{Camb} evaluate the projection one cosmology at a time, looping over multipoles and wavenumbers and interpolating tabulated spherical Bessel functions at every argument $k(\tau_0 - \tau)$. \textsc{Disco-CMB} instead performs the projection for all cosmologies at once using efficient GPU matrix products over a shared grid of comoving distances $\chi = \tau_0 - \tau$ and wavenumbers $k$ with a single cached table of Bessel functions.

Sharing a table of Bessel functions requires the source functions to be evaluated at the same $k\chi$ for each cosmology, but the solver itself saves them at fixed times which each correspond to different comoving distances. The narrow visibility peak around recombination also falls at a different comoving distance in each. A fixed distance grid cannot effectively capture the narrow visibility peak for all cosmologies. We therefore stretch the distance grid of each cosmology $j$ by $s_j = \chi_*^{(j)}/\chi_*^{\rm fid}$, the comoving distance to last scattering relative to some provided fiducial cosmology. With $\chi = s_j\chi'$ and $k = k'/s_j$, the line-of-sight integral becomes:
\begin{equation}
  \label{eq:los_stretch}
  \Theta^{(j)}_\ell\!\left(k'/s_j\right) = s_j \int \mathrm{d}\chi'\, S^{(j)}\!\left(k'/s_j,\, s_j\chi'\right) j_\ell(k'\chi')\,,
\end{equation}
so recombination falls at the same fiducial $\chi'_*$ for every cosmology and the Bessel function kernel $j_\ell(k'\chi')$ can be re-used for all cosmologies. The sources are correspondingly resampled onto the stretched comoving distances $\chi' = \chi/s_j$ and denser grid of wavemodes using Lagrange stencil and cubic spline interpolators respectively. The line-of-sight integral then becomes a sum over the distance samples $\chi'_i$ and the three source terms $S_{j_0}$, $S_{j_1}$ and $S_{j_2}$ for each cosmology:
\enlargethispage*{3\baselineskip}
\begin{equation}
  \label{eq:los_contract}
  \Theta^{(j)}_\ell\!\left(k'/s_j\right) = s_j \sum_{i}\sum_{n=0}^{2} S^{(j)}_{j_n}\!\left(k'/s_j,\, s_j\chi'_i\right) B_{n\ell}(k', \chi'_i)\,,
\end{equation}
where the table $B_{n\ell}(k', \chi'_i) = w_i\, j_\ell^{(n)}(k'\chi'_i)$ holds the $n$-th derivative of $j_\ell$ multiplied by the trapezoidal weights $w_i$ of the distance grid.

\noindent The $E$-mode transfer function uses the table $B_{n\ell}(k', \chi'_i) = w_i\sqrt{(\ell+2)!/(\ell-2)!}\,j_\ell(k'\chi'_i)/(k'\chi'_i)^2$ \cite{Zaldarriaga1997}. Since the tables depend only on the provided fiducial cosmology, they are computed just once at the start and reused across all cosmologies in the batch.

The angular power spectra $C_\ell^{XY} = 4\pi\int \mathrm{d}\ln k\,\mathcal{P}_\mathcal{R}(k)\,\Theta^X_\ell(k)\,\Theta^Y_\ell(k)$ then follow from a simple trapezoidal integration in $k$ over wavemodes, and the lensed power spectra are computed from the unlensed spectra using the full-sky correlation-function method of \cite{Challinor2005}. As with the Bessel kernel of equation~\eqref{eq:los_contract}, we tabulate the Wigner $d$-functions once at fixed angular separations, so the forward and inverse Legendre transforms of each batch become matrix products and only the deflection damping factor of each cosmology requires elementwise evaluation. Since each cosmology needs its own array of damping factors over every multipole and angular separation, we process the batches of cosmologies in chunks to keep these arrays within the memory of the GPU.

\section{Validation}
\label{sec:validation}

We validate \textsc{Disco-EB} and \textsc{Disco-CMB} by measuring the accuracy of their output spectra against a high-precision run of \textsc{Class} \cite{Lesgourgues2011,Blas2011}. We then time them against \textsc{Class} and \textsc{Camb} \cite{Lewis2000} at settings as similar as possible. Finally, we measure the accuracy of the same settings-equivalent \textsc{Class} and \textsc{Camb} relative to the high-precision run of \textsc{Class}, which helps determine how much of the measured accuracy of \textsc{Disco-EB} and \textsc{Disco-CMB} is due to the choice of settings themselves as opposed to the underlying solver. Throughout, we use version 3.4.1 of \textsc{Class} and version 1.6.6 of \textsc{Camb}, both through their Python wrappers.

In these validation runs we test four flat models: $\Lambda$CDM, $\Lambda$CDM with one massive neutrino ($\Lambda$CDM + $m_\nu$), a dark-energy fluid with a Chevallier-Polarski-Linder (CPL) \cite{Chevallier2001,Linder2003} equation of state $w(a) = w_0 + w_a(1-a)$ ($w_0w_a$CDM), and the two extensions combined. To avoid tuning the accuracy to a single cosmology, we calculate the accuracies for 32 cosmologies drawn from a Latin hypercube \cite{McKay1979} prior over a box of $\pm5\sigma$ around the Planck 2018 TT,TE,EE+lowE constraints \cite{Planck2018VI} in $\omega_b$, $\omega_c$, $100\theta_s$, $n_s$ and $\ln(10^{10}A_s)$, with reionisation set between $z_{\rm re} = 5$ and $10.5$. The dark-energy models include $w_0$ and $w(a \to 0)$ between $-0.95$ and $-0.5$, and the neutrino models a mass between $0.06$ and $0.3$~eV. We fix $T_{\rm cmb} = 2.7255$~K, $Y_{\rm He} = 0.2454$ and $N_{\rm eff} = 3.046$, of which the massive species replaces one unit. All of the tested solvers use the \textsc{Recfast} \cite{Seager1999,Seager2000,Wong2008} recombination code, the same $\tanh$ reionisation history \cite{Lewis2008} with helium reionising at $z = 3.5$, and a dark-energy fluid of unit sound speed. For each batch we compute the linear matter power spectrum of cold dark matter and baryons today for $10^{-4} \le k \le 1\,{\rm Mpc}^{-1}$, and both the lensed and unlensed TT, TE and EE spectra and $\phi\phi$ spectrum for $2 \le \ell \le 2500$.

As a high precision reference we use \textsc{Class} at the settings of its own \texttt{cl\_ref.pre} precision file where possible: Boltzmann hierarchies up to multipole $50$ ($25$ for polarisation), a relative perturbations solver tolerance of $10^{-6}$, sources sampled ten times more finely in time, and a far finer sampling in wavenumber, multipole and lensing angle. It retains the usual tight-coupling approximation, radiation streaming approximation from $k\tau = 240$ and ultra-relativistic fluid approximation from $k\tau = 50$. The only substantial change is in the massive-neutrino models where we relax the tolerance of the neutrino momentum quadrature from $10^{-10}$ to $10^{-5}$, which reduces \textsc{Class}' run time from hours to minutes per cosmology.

For each of the comparison runs, we integrate with a relative and absolute tolerance of $10^{-4}$ over 600 output times, and truncate the hierarchies to $\ell_{\rm max} = 15$ for the photon temperature, $8$ for the polarisation, $14$ for the massless neutrinos ($20$ for the matter power spectrum) and $15$ for each of the three momentum bins of the massive neutrino. \textsc{Disco-EB} uses no tight-coupling, radiation-streaming or fluid approximations. To avoid tuning accuracies by optimising wavemode grids, we use the same grid of wavemodes that \textsc{Class} selects during its runs: around 100 modes for the matter power spectrum, and 650 modes for the CMB spectra. Some settings cannot be perfectly matched however: \textsc{Camb} and \textsc{Class} must both start with the tight-coupling approximation turned on, and both \textsc{Class} and \textsc{Camb} derive some of their settings internally in a way that cannot be controlled by the user, and in some cases cannot even be queried by the user. For example, \textsc{Class} automatically chooses the number of momentum bins for massive neutrinos, and \textsc{Camb} automatically chooses the grid of wave modes to sample. Table~\ref{tab:settings} details the full list of settings used for each run.

\begin{table}[tbp]
  \centering
  \small
  \begin{tabular}{lcccc}
    \toprule
    & \textsc{Disco} & \textsc{Class} & \textsc{Camb} & \textsc{Class} \\
    & & equivalent & matched & reference \\
    \midrule
    Relative tolerance & $10^{-4}$ & $10^{-4}$ & $10^{-4}$ & $10^{-6}$ \\
    $\ell_{\rm max}$, photon temperature & 15 & 15 & 11 & 50 \\
    $\ell_{\rm max}$, photon polarisation & 8 & 8 & 11 & 25 \\
    $\ell_{\rm max}$, massless neutrinos, $C_\ell$ ($P(k)$) & 14 (20) & 14 (20) & 14 (14) & 50 \\
    $\ell_{\rm max}$, massive neutrino & 15 & 15 & 10 & 50 \\
    Neutrino momentum bins & 3 & automatic & 3 & automatic \\
    Tight coupling approximation & none & on & on & on \\
    Radiation streaming approximation & none & none & none & $k\tau > 240$ \\
    Ultra-relativistic fluid approximation & none & none & none & $k\tau > 50$ \\
    Massive-neutrino fluid approximation& none & none & none & none \\
    Wave modes, $C_\ell$ & 643--646 & 645--648 & 642--648 & automatic \\
    Wave modes, $P(k)$ & 101 & 114 & 183--185 & automatic \\
    Source sampling times, $C_\ell$ & 600 & 596 & automatic & automatic \\
    \bottomrule
  \end{tabular}
  \caption{\label{tab:settings} Numerical settings used for each run. Where possible we use exactly the same settings, time and wave mode grids for our comparison runs, however \textsc{Camb} does not expose the same level of control as \textsc{Class} and \textsc{Disco-EB}: ``automatic'' denotes a setting that the code chooses internally and does not expose. The reference run uses extremely high-precision settings drawn from \texttt{cl\_ref.pre}.}
\end{table}

\oneraggedpage\pagebreak 
\subsection{Accuracy}
\label{sec:validation_accuracy}

We report three measures of accuracy against the reference, each as the largest value over all 32 cosmologies in the batch:

\begin{itemize}
  \item The largest relative difference over all multipoles, or over all wavenumbers for the matter power spectrum:
    \begin{equation}
      \left|\frac{C_\ell}{C_\ell^{\rm ref}} - 1\right|\,.
      \label{eq:relative_difference}
    \end{equation}
    The TE spectrum crosses zero, so for TE we use $|\Delta C_\ell^{TE}|/(C_\ell^{TT}C_\ell^{EE})^{1/2}$ instead.
  \item The largest difference of a single multipole in units of its full-sky cosmic variance:
    \begin{equation}
      \frac{|\Delta C_\ell|}{\sigma_\ell}\,, \qquad \sigma_\ell = \sqrt{\frac{2}{2\ell+1}}\,C_\ell\,, \qquad \sigma_\ell^{TE} = \sqrt{\frac{C_\ell^{TT}C_\ell^{EE} + \left(C_\ell^{TE}\right)^2}{2\ell+1}}\,.
      \label{eq:cosmic_variance}
    \end{equation}
    This measure penalises inaccuracy at the high multipoles where cosmic variance is small.
  \item The shift in $\chi^2$ of the Planck 2018 \textsc{Plik}-lite TTTEEE likelihood \cite{Planck2018V} when the lensed spectra of a comparison run replace those of the high-precision reference. The likelihood is Gaussian in the binned band powers, so a set of lensed spectra binned into the model vector $\mathbf{m}$ has:
    \begin{equation}
      \chi^2(\mathbf{m}) = (\mathbf{d} - \mathbf{m})^\top \mathbf{C}^{-1} (\mathbf{d} - \mathbf{m}) = -2\ln\mathcal{L} + {\rm const}\,,
      \label{eq:chi2}
    \end{equation}
    where $\mathbf{d}$ holds the band powers of the data, $\mathbf{C}$ is their covariance and for accuracy comparison $A_{\rm planck} = 1$ is fixed. Denoting $\Delta\mathbf{m} = \mathbf{m}_{\rm run} - \mathbf{m}_{\rm ref}$ as the difference between the binned spectra of a comparison run and the reference, replacing the reference with the lower-precision run shifts the $\chi^2$ by:
    \begin{equation}
      \Delta\chi^2 = \chi^2(\mathbf{m}_{\rm run}) - \chi^2(\mathbf{m}_{\rm ref}) = \Delta\mathbf{m}^\top \mathbf{C}^{-1} \Delta\mathbf{m} - 2\,\Delta\mathbf{m}^\top \mathbf{C}^{-1} (\mathbf{d} - \mathbf{m}_{\rm ref})\,.
      \label{eq:delta_chi2}
    \end{equation}
    Assuming the high-precision reference model matches the data well, $\mathbf{d} \approx \mathbf{m}_{\rm ref}$:
    \begin{equation}
      \chi^2_{\rm diff} = \Delta\mathbf{m}^\top \mathbf{C}^{-1} \Delta\mathbf{m}\,,
      \label{eq:chi2_diff}
    \end{equation}
    which does not depend on any particular realisation of the data. A value well below one means that Planck could not distinguish the two sets of spectra. It also bounds the bias of any inferred parameters since for a Gaussian likelihood linearised about its best fit, the shift $\delta\theta$ of any parameter with uncertainty $\sigma_\theta$ obeys:
    \begin{equation}
      \frac{|\delta\theta|}{\sigma_\theta} \le \sqrt{\chi^2_{\rm diff}}\,.
      \label{eq:bias_bound}
    \end{equation}
\end{itemize}

\begin{table}[tbp]
  \centering
  \small
  \begin{tabular}{lcccccccc}
    \toprule
    & & \multicolumn{4}{c}{Unlensed} & \multicolumn{3}{c}{Lensed} \\
    \cmidrule(lr){3-6} \cmidrule(lr){7-9}
    Model & $P(k)$ & TT & TE & EE & $\phi\phi$ & TT & TE & EE \\
    \midrule
    \multicolumn{9}{l}{\emph{\textsc{Disco}}} \\
    $\Lambda$CDM & 0.26 & 0.18 & 0.22 & 0.36 & 0.32 & 0.13 & 0.22 & 0.34 \\
    $\Lambda$CDM + $m_\nu$ & 0.07 & 0.15 & 0.24 & 0.35 & 0.24 & 0.11 & 0.23 & 0.34 \\
    $w_0w_a$CDM & 0.27 & 0.17 & 0.24 & 0.36 & 0.32 & 0.12 & 0.24 & 0.32 \\
    $w_0w_a$CDM + $m_\nu$ & 0.07 & 0.14 & 0.22 & 0.32 & 0.24 & 0.11 & 0.22 & 0.31 \\
    \midrule
    \multicolumn{9}{l}{\emph{\textsc{Class}}} \\
    $\Lambda$CDM & 0.28 & 0.17 & 0.15 & 0.29 & 0.32 & 0.15 & 0.13 & 0.22 \\
    $\Lambda$CDM + $m_\nu$ & 0.08 & 0.15 & 0.17 & 0.27 & 0.10 & 0.14 & 0.16 & 0.21 \\
    $w_0w_a$CDM & 0.30 & 0.16 & 0.15 & 0.30 & 0.32 & 0.15 & 0.14 & 0.22 \\
    $w_0w_a$CDM + $m_\nu$ & 0.09 & 0.16 & 0.17 & 0.28 & 0.09 & 0.14 & 0.15 & 0.21 \\
    \midrule
    \multicolumn{9}{l}{\emph{\textsc{Camb}}} \\
    $\Lambda$CDM & 0.10 & 0.28 & 0.36 & 0.49 & 0.25 & 0.28 & 0.35 & 0.48 \\
    $\Lambda$CDM + $m_\nu$ & 0.15 & 0.27 & 0.36 & 0.49 & 0.23 & 0.27 & 0.35 & 0.49 \\
    $w_0w_a$CDM & 0.11 & 0.27 & 0.46 & 0.49 & 0.25 & 0.27 & 0.45 & 0.48 \\
    $w_0w_a$CDM + $m_\nu$ & 0.14 & 0.26 & 0.38 & 0.48 & 0.22 & 0.26 & 0.37 & 0.48 \\
    \bottomrule
  \end{tabular}
  \caption{\label{tab:accuracy} Largest relative difference over each batch of 32 cosmologies, in percent, compared to the high-precision \textsc{Class} reference. The matter power spectrum covers $10^{-4} \le k \le 1\,{\rm Mpc}^{-1}$ and the CMB spectra $2 \le \ell \le 2500$.}
\end{table}

\begin{table}[tbp]
  \centering
  \small
  \begin{tabular}{lccccccc}
    \toprule
    & \multicolumn{4}{c}{Unlensed} & \multicolumn{3}{c}{Lensed} \\
    \cmidrule(lr){2-5} \cmidrule(lr){6-8}
    Model & TT & TE & EE & $\phi\phi$ & TT & TE & EE \\
    \midrule
    \multicolumn{8}{l}{\emph{\textsc{Disco}}} \\
    $\Lambda$CDM & 0.09 & 0.10 & 0.18 & 0.15 & 0.06 & 0.07 & 0.11 \\
    $\Lambda$CDM + $m_\nu$ & 0.06 & 0.09 & 0.16 & 0.10 & 0.05 & 0.06 & 0.10 \\
    $w_0w_a$CDM & 0.09 & 0.10 & 0.18 & 0.15 & 0.06 & 0.07 & 0.11 \\
    $w_0w_a$CDM + $m_\nu$ & 0.06 & 0.09 & 0.15 & 0.10 & 0.04 & 0.06 & 0.10 \\
    \midrule
    \multicolumn{8}{l}{\emph{\textsc{Class}}} \\
    $\Lambda$CDM & 0.07 & 0.10 & 0.14 & 0.16 & 0.06 & 0.08 & 0.09 \\
    $\Lambda$CDM + $m_\nu$ & 0.06 & 0.11 & 0.14 & 0.03 & 0.06 & 0.09 & 0.09 \\
    $w_0w_a$CDM & 0.07 & 0.10 & 0.15 & 0.16 & 0.06 & 0.08 & 0.09 \\
    $w_0w_a$CDM + $m_\nu$ & 0.07 & 0.11 & 0.14 & 0.03 & 0.06 & 0.09 & 0.09 \\
    \midrule
    \multicolumn{8}{l}{\emph{\textsc{Camb}}} \\
    $\Lambda$CDM & 0.02 & 0.03 & 0.05 & 0.08 & 0.02 & 0.03 & 0.04 \\
    $\Lambda$CDM + $m_\nu$ & 0.02 & 0.03 & 0.06 & 0.09 & 0.02 & 0.02 & 0.03 \\
    $w_0w_a$CDM & 0.02 & 0.03 & 0.05 & 0.08 & 0.02 & 0.03 & 0.04 \\
    $w_0w_a$CDM + $m_\nu$ & 0.02 & 0.03 & 0.06 & 0.09 & 0.02 & 0.02 & 0.03 \\
    \bottomrule
  \end{tabular}
  \caption{\label{tab:cosmic_variance} Largest relative difference amongst all multipoles over the 32 cosmologies, in units of cosmic variance $\sigma_\ell$, compared to the high-precision \textsc{Class} reference over $2 \le \ell \le 2500$.}
\end{table}

\begin{table}[tbp]
  \centering
  \small
  \begin{tabular}{lccc}
    \toprule
    Model & \textsc{Disco} & \textsc{Class} & \textsc{Camb} \\
    \midrule
    $\Lambda$CDM & 0.26 & 0.21 & 0.09 \\
    $\Lambda$CDM + $m_\nu$ & 0.22 & 0.19 & 0.04 \\
    $w_0w_a$CDM & 0.26 & 0.21 & 0.09 \\
    $w_0w_a$CDM + $m_\nu$ & 0.23 & 0.19 & 0.04 \\
    \bottomrule
  \end{tabular}
  \caption{\label{tab:delta_chi2} Largest $\chi^2_{\rm diff}$ over the 32 cosmologies under the \textsc{Plik}-lite TTTEEE likelihood.}
\end{table}

\noindent Table~\ref{tab:accuracy} shows the relative differences between each solver and the high-precision reference. Amongst all wavemodes and multipoles of the 32 cosmologies tested, the output of \textsc{Disco} lies at most $0.36\%$ away from the reference. The largest differences are in the unlensed EE spectrum and the lensing potential at high multipoles. \textsc{Class} at the equivalent settings agrees with the high-precision run to a similar level, with its largest difference of $0.32\%$ in the lensing potential at high multipoles. The two runs differ from the reference by similar amounts, in the same spectra and at similar scales. \textsc{Camb} at the closest equivalent settings we could pick differs from the reference by up to $0.49\%$. The error of the \textsc{Disco} solver is therefore of a similar magnitude to that expected from traditional codes at the same settings, and we find no particularly large error that would point to a problem with our implementation.

\pagebreak[1]
Relative to cosmic variance (table~\ref{tab:cosmic_variance}), no multipole of \textsc{Disco} differs from the reference by more than $0.18\,\sigma_\ell$ in the unlensed spectra or $0.11\,\sigma_\ell$ in the lensed spectra. The corresponding values for \textsc{Class} at the equivalent settings are $0.16\,\sigma_\ell$ and $0.09\,\sigma_\ell$. An experiment limited by cosmic variance at every multipole up to $\ell = 2500$ would thus see errors below a fifth of its statistical uncertainty per multipole from either code.

Table~\ref{tab:delta_chi2} shows that the largest $\chi^2_{\rm diff}$ of each batch is $0.22$ to $0.26$ for \textsc{Disco} and $0.19$ to $0.21$ for \textsc{Class}. By the bound of equation~\eqref{eq:bias_bound}, no parameter that this likelihood constrains shifts by more than $\sqrt{0.26} \simeq 0.5\,\sigma$ with either code. \textsc{Disco} thus perturbs a Planck analysis by an amount comparable to \textsc{Class} at the same settings. This bound is a property of the settings and not of the implementation. Analyses that require a smaller bias should tighten the settings in whichever code they use.

\subsection{Speed}
\label{sec:validation_speed}

We also compare the runtimes of the three codes at the equivalent settings of table~\ref{tab:settings}, on batches of cosmologies ranging in size from $N = 1, 2, 4, \ldots$ up to $128$ cosmologies. We run \textsc{Disco} on an NVIDIA RTX 4070 SUPER with 12~GB of memory, and \textsc{Class} and \textsc{Camb} on a 16 core/32 thread AMD Ryzen 9 7950X with 128~GB of memory. Both chips retail at a similar price and draw a similar amount of power. Where the number of cosmologies in the batch $N$ is less than the 32 available threads, we allow each solve to parallelise its wave mode integrations over threads using OpenMP. Otherwise we run multiple processes of \textsc{Class} and \textsc{Camb} in parallel, each on a separate thread, as this is more efficient since not all of \textsc{Class} and \textsc{Camb}'s work can be parallelised by OpenMP. The runtime of each batch is divided by $N$ to give the time per solve. We exclude compile times from the reported runtimes, as they are a one-off cost per model and batch size that is quickly amortised over repeated calls during model fitting.

\begin{figure}[tbp]
  \centering
  \includegraphics[width=\textwidth]{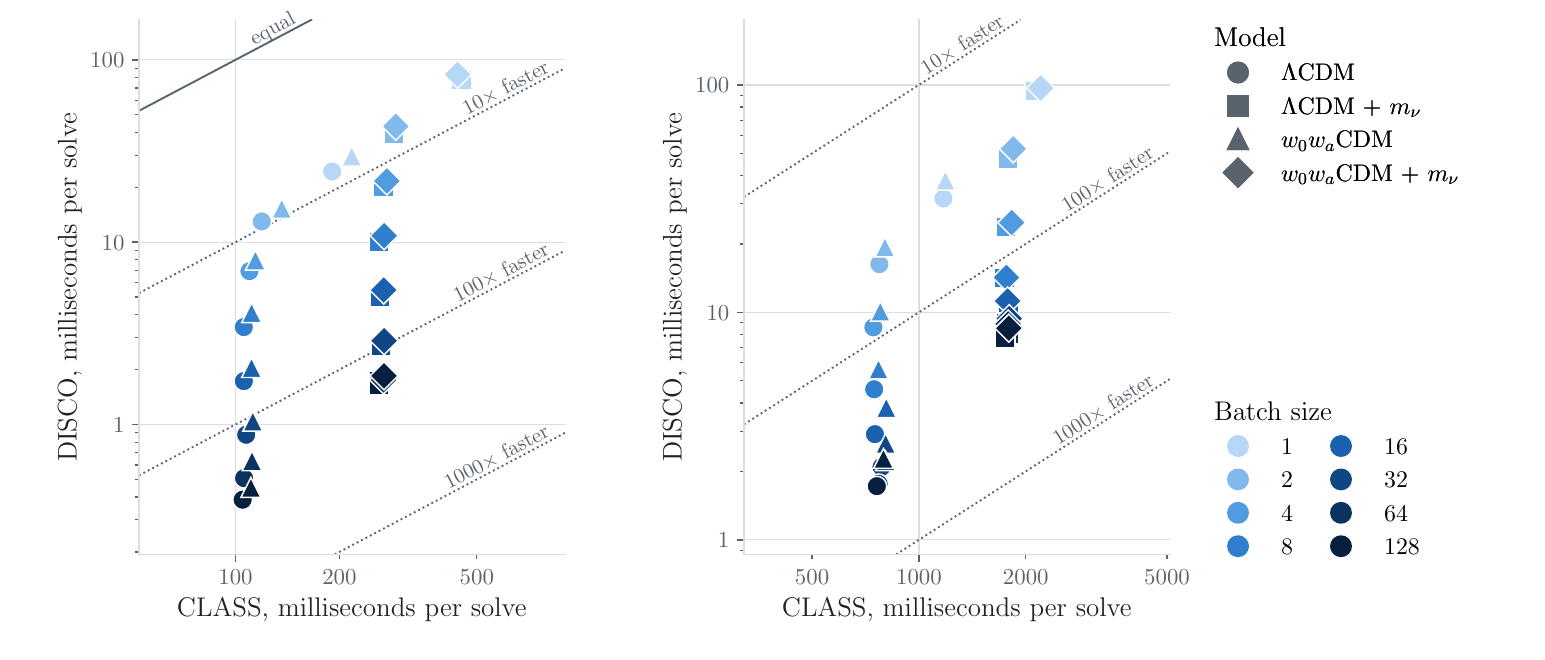}\\[1ex]
  \includegraphics[width=\textwidth]{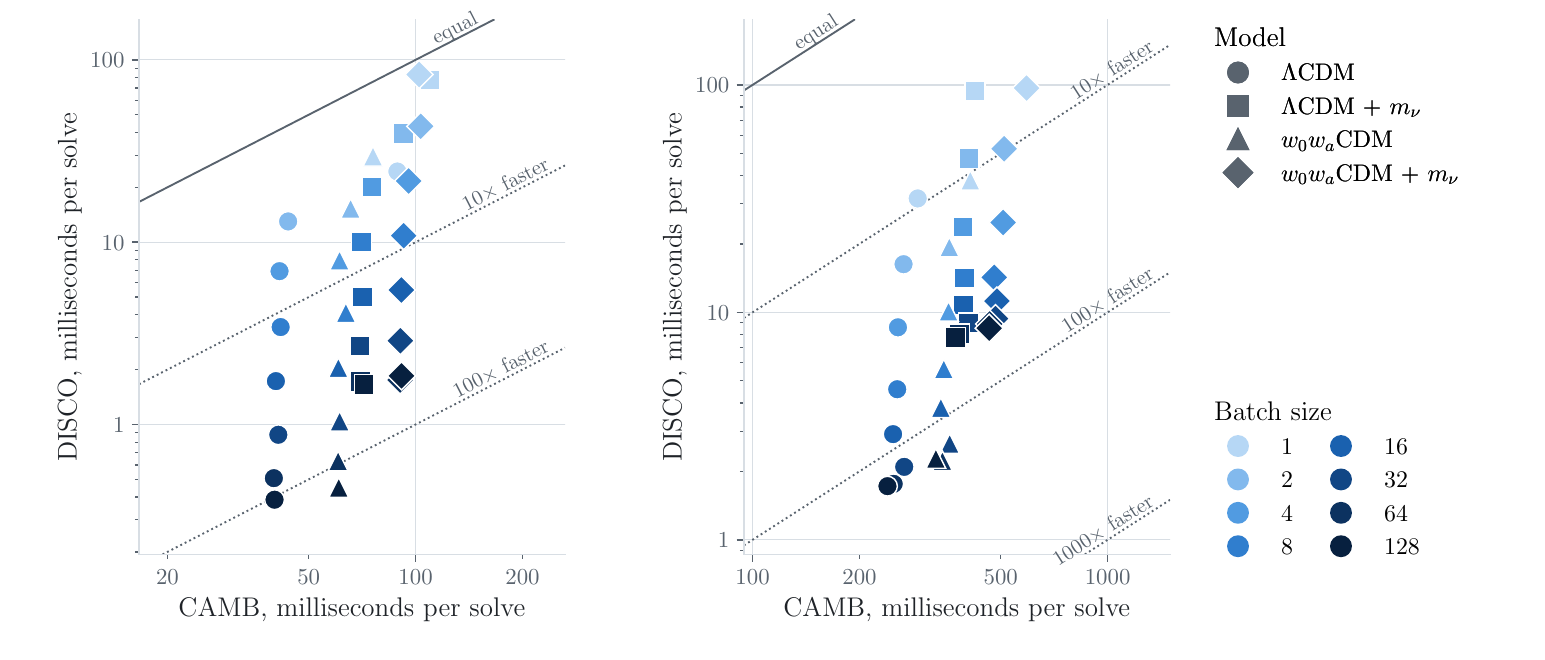}
  \caption{\label{fig:runtime} Run time per solve of \textsc{Disco} on the GPU (an NVIDIA RTX 4070 SUPER) against \textsc{Class} (top) and \textsc{Camb} (bottom) on the CPU (the 32 threads of an AMD Ryzen 9 7950X), for the matter power spectrum $P(k)$ (left) and the lensed and unlensed CMB spectra $C_\ell$ (right).}
\end{figure}

\begin{figure}[tbp]
  \centering
  \includegraphics[width=\textwidth]{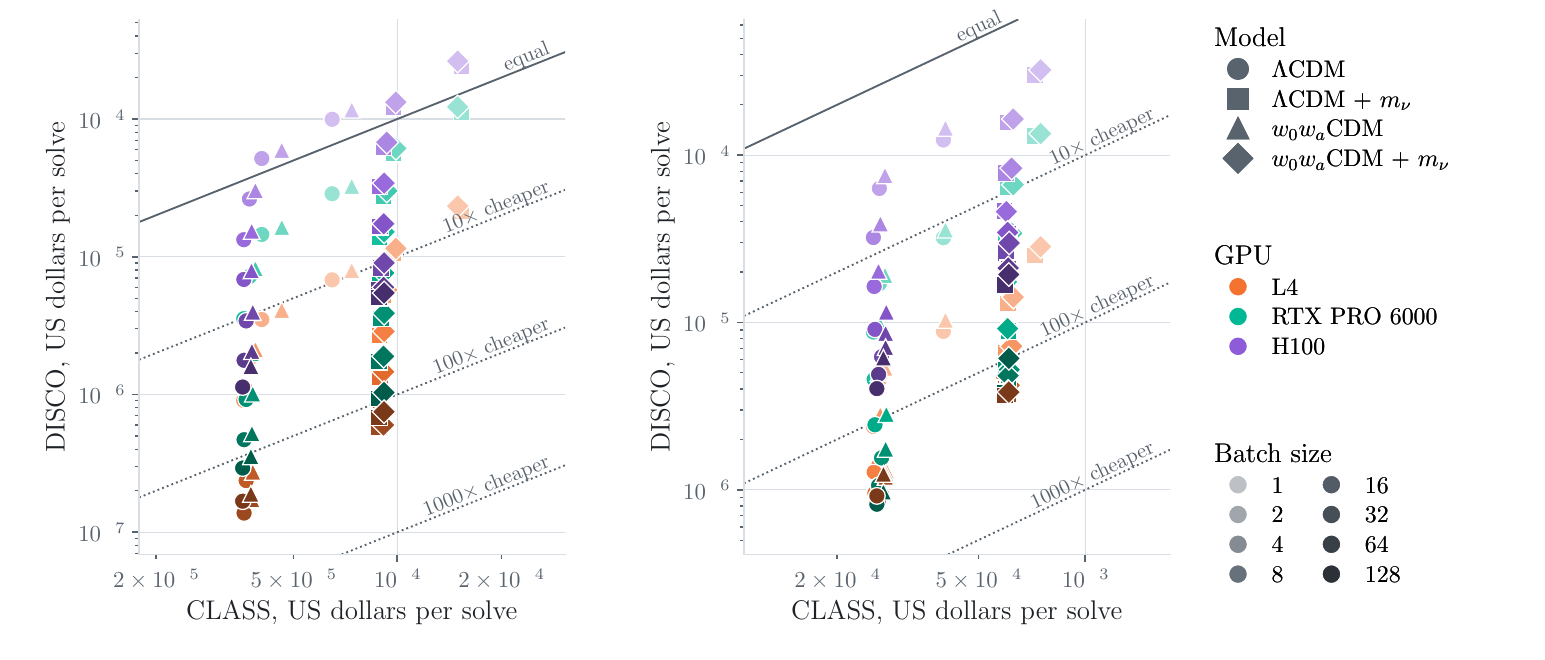}\\[1ex]
  \includegraphics[width=\textwidth]{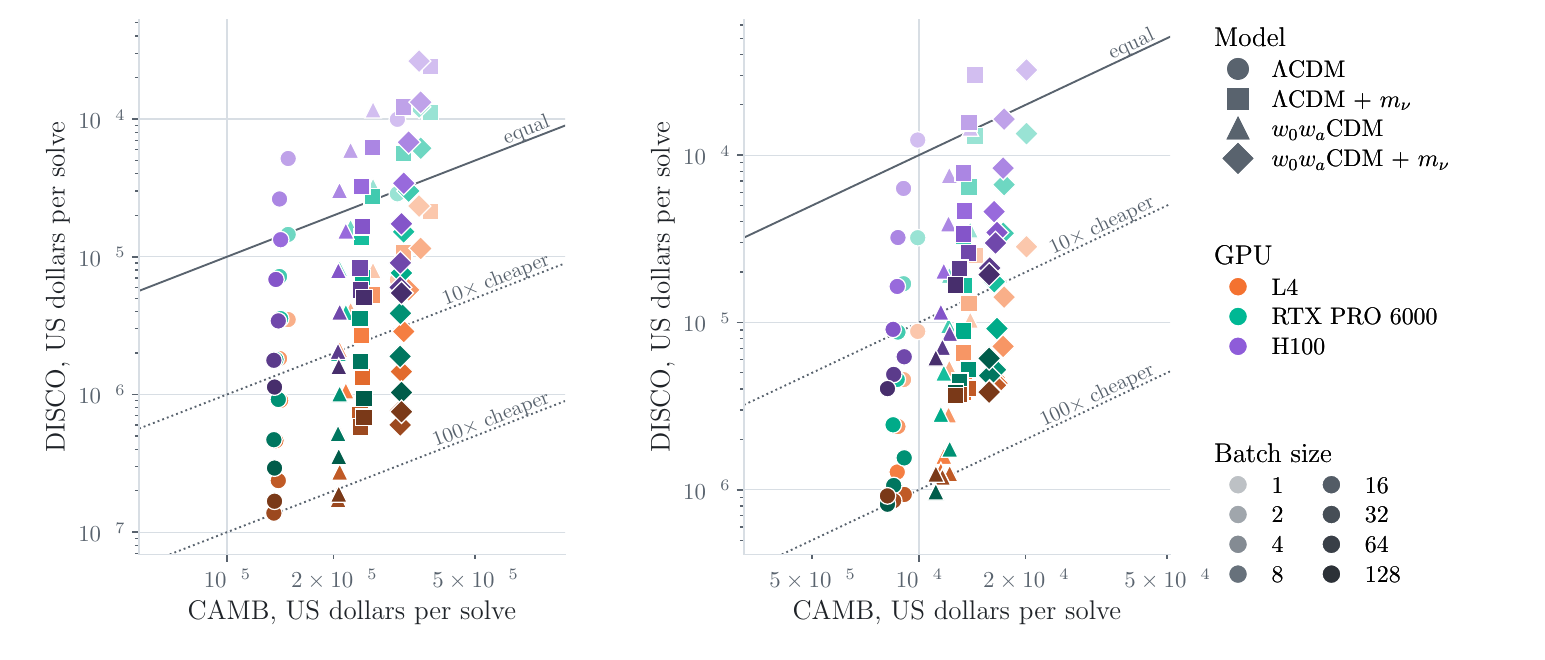}
  \caption{\label{fig:cost} Cost per solve at on-demand cloud prices of \textsc{Disco} on three datacentre GPUs against \textsc{Class} (top) and \textsc{Camb} (bottom) on the CPU, for the matter power spectrum $P(k)$ (left) and the lensed and unlensed CMB spectra $C_\ell$ (right). The CPU price is that of an AWS c6a.8xlarge instance (the closest datacentre equivalent to the AMD Ryzen 9 7950X), and the GPU prices are drawn from the Google Cloud Platform on which these tests were run.}
\end{figure}

\begin{table}[tbp]
  \centering
  \small
  \setlength{\tabcolsep}{4pt}
  \begin{tabular}{lcccccccccc}
    \toprule
    & & & \multicolumn{3}{c}{$N = 1$ (ms)} & \multicolumn{3}{c}{$N = 128$ (ms)} & \multicolumn{2}{c}{Speed-up} \\
    \cmidrule(lr){4-6} \cmidrule(lr){7-9} \cmidrule(lr){10-11}
    Model & $D$ & nnz & \textsc{Disco} & \textsc{Class} & \textsc{Camb} & \textsc{Disco} & \textsc{Class} & \textsc{Camb} &  \textsc{Class} & \textsc{Camb} \\
    \midrule
    \multicolumn{11}{l}{\emph{CMB spectra}} \\
    $\Lambda$CDM & 42 & 150 & 32 & 1172 & 292 & 1.7 & 761 & 240 & 442 & 139 \\
    $\Lambda$CDM + $m_\nu$ & 90 & 342 & 94 & 2123 & 423 & 7.8 & 1748 & 373 & 225 & 48 \\
    $w_0w_a$CDM & 44 & 171 & 38 & 1188 & 410 & 2.3 & 795 & 328 & 348 & 144 \\
    $w_0w_a$CDM + $m_\nu$ & 92 & 375 & 97 & 2202 & 591 & 8.5 & 1791 & 464 & 210 & 54 \\
    \midrule
    \multicolumn{11}{l}{\emph{Matter power spectrum}} \\
    $\Lambda$CDM & 48 & 162 & 24 & 191 & 89 & 0.39 & 105 & 40 & 271 & 104 \\
    $\Lambda$CDM + $m_\nu$ & 96 & 354 & 77 & 451 & 110 & 1.7 & 261 & 72 & 157 & 43 \\
    $w_0w_a$CDM & 50 & 183 & 30 & 217 & 76 & 0.45 & 111 & 61 & 245 & 134 \\
    $w_0w_a$CDM + $m_\nu$ & 98 & 387 & 83 & 440 & 102 & 1.8 & 269 & 91 & 146 & 49 \\
    \bottomrule
  \end{tabular}
  \caption{\label{tab:timings} Run time per solve in milliseconds of \textsc{Disco}, \textsc{Class} and \textsc{Camb} for one cosmology and for a batch of 128, with the speed-up of \textsc{Disco} over each CPU code at $N = 128$. $D$ is the number of perturbation states that \textsc{Disco-EB} integrates per wave mode and nnz the number of non-zero entries of its Jacobian after symbolically tracing its sparsity pattern.}
\end{table}

\begin{table}[tbp]
  \centering
  \small
  \begin{tabular}{lcccc}
    \toprule
    & RTX 4070 SUPER & L4 & RTX PRO 6000 & H100 \\
    \midrule
    Memory (GB) & 12 & 24 & 96 & 80 \\
    FP32 cores & 7{\,}168 & 7{\,}424 & 24{\,}064 & 16{\,}896 \\
    Base clock (MHz) & 1980 & 795 & 1590 & 1590 \\
    FP32 (TFLOPS) & 36 & 30 & 120 & 67 \\
    Price (\$ per hour) & -- & 0.80 & 4.50 & 10.98 \\
    \midrule
    \multicolumn{5}{l}{\emph{CMB spectra} (ms per solve)} \\
    $\Lambda$CDM & 1.7 & 4.1 & 0.66 & 1.3 \\
    $\Lambda$CDM + $m_\nu$ & 7.8 & 16 & 3.1 & 5.5 \\
    $w_0w_a$CDM & 2.3 & 5.6 & 0.78 & 2.0 \\
    $w_0w_a$CDM + $m_\nu$ & 8.5 & 17 & 4.9 & 6.3 \\
    \midrule
    \multicolumn{5}{l}{\emph{Matter power spectrum} (ms per solve)} \\
    $\Lambda$CDM & 0.39 & 0.75 & 0.23 & 0.37 \\
    $\Lambda$CDM + $m_\nu$ & 1.7 & 3.1 & 0.75 & 1.7 \\
    $w_0w_a$CDM & 0.45 & 0.85 & 0.28 & 0.52 \\
    $w_0w_a$CDM + $m_\nu$ & 1.8 & 3.4 & 0.83 & 1.8 \\
    \bottomrule
  \end{tabular}
  \caption{\label{tab:gpus} Run time per solve in milliseconds for a batch of $N = 128$ cosmologies on four different GPUs. The single-precision throughput assumes each GPU's boost rather than base clock speed.}
\end{table}

\pagebreak[10]
Figure~\ref{fig:runtime} and table~\ref{tab:timings} show the run times of the three codes. Computing the matter power spectrum for one or two cosmologies with \textsc{Disco} is not always much faster than with \textsc{Class} or \textsc{Camb}, because this workload of a few hundred independent wave mode integrations does not saturate the GPU. However, as the batch size grows and more of the GPU's cores are given some trajectories to integrate, the time per solve falls rapidly. The CPU codes already occupy every thread at $N = 1$, so their time per solve falls relatively little with the batch size, whereas \textsc{Disco}'s time per solve falls proportionally to $N$ and levels off only as the device saturates around $N \sim 64$ cosmologies. At $N = 128$ \textsc{Disco} computes the $\Lambda$CDM matter power spectra in $0.39$~ms, 271 times faster than \textsc{Class} and 104 times faster than \textsc{Camb}, whilst avoiding the tight-coupling approximation in its entirety.

\enlargethispage*{2\baselineskip}
The CMB power spectra on the other hand do see some meaningful speed-up even at small batch sizes, as the line-of-sight integration can be efficiently chunked into lots of small matrix-vector products that can be distributed across the cores of the GPU. At $N = 1$ \textsc{Disco} computes the lensed and unlensed spectra of a $\Lambda$CDM cosmology in $32$~ms, 37 times faster than \textsc{Class} and 9 times faster than \textsc{Camb}. At $N = 128$ \textsc{Disco} takes $1.7$~ms, 442 times faster than \textsc{Class} and 139 times faster than \textsc{Camb}.

Over all four models and all spectra the speed-up at $N = 128$ ranges from 146 to 442 over \textsc{Class} and 43 to 144 over \textsc{Camb}. \textsc{Camb}, which runs shorter hierarchies (table~\ref{tab:settings}), is $1.8$ to $4.7$ times faster than \textsc{Class} in this comparison.

The massive-neutrino models effectively test the sparse Jacobian of section~\ref{sec:sparse_jacobians}. One massive neutrino species with three momentum bins adds $3 \times 16 = 48$ states to each wave mode, which raises the dimensionality of the CMB solve from $D = 42$ to $90$. A dense LU factorisation costs $\mathcal{O}(D^3)$, so a solver that factorised the full Jacobian at every step would spend $(90/42)^3 \simeq 10$ times longer on its linear algebra. The number of non-zero entries of the Jacobian grows only from 150 to 342 however, a factor of $2.3$. \textsc{Disco} only slows down by $3.7$ to $4.5\times$ compared to the expected $10\times$, but does not quite reach the full $2.3\times$ potential because the minimum degree re-ordering algorithm is not perfect and some fill-in during factorisation still occurs.

We also run the same tests on the kind of datacentre GPUs that are usually available to researchers via high performance compute clusters. Specifically the H100, RTX PRO 6000 and L4, which are all designed for high-throughput workloads. The results are shown in table~\ref{tab:gpus}. The L4 is the slowest of the bunch, despite its similar core count as the 4070 SUPER, due to its lower base clock speed. The H100 is the fastest of the three, but it is also by far the most expensive. To account for the different hardware, we convert the times to a cost using on-demand cloud prices from the Google Cloud Platform where these tests were run, as shown in figure~\ref{fig:cost}. Per solve, the RTX PRO 6000 costs 0.8 to 1.9 times as much as the L4 and the H100 4 to 8 times as much. With the RTX PRO 6000 and H100 we pay mostly for memory, and double-precision and tensor cores, which \textsc{Disco} doesn't need.

\section{Applications}
\label{sec:applications}

\enlargethispage{1\baselineskip}
In this section we demonstrate the use of Disco in three example applications. Section~\ref{sec:model_comparison} compares one-parameter extensions of $\Lambda$CDM using the Bayesian model evidence, which \textsc{Disco} computes efficiently thanks to its ability to efficiently batch solve cosmologies on the GPU. Section~\ref{sec:profile_likelihoods} uses profile likelihoods to test whether the CMB and BAO prefer a negative sum of neutrino masses, a parallel optimisation problem  \textsc{Disco} is also well suited to solve. Section~\ref{sec:fisher_forecasts} forecasts whether the Simons Observatory will be able to detect light relics, using \textsc{Disco}'s precise auto-derived gradients of the power spectra. Each analysis is presented in the examples section of the \textsc{Disco-CMB} codebase as a self-contained notebook, which also defines its likelihoods.

\subsection{Bayesian model comparison of one-parameter extensions of \texorpdfstring{$\Lambda$CDM}{LCDM}}
\label{sec:model_comparison}

As a first example we consider Bayesian model comparison of one-parameter extensions of $\Lambda$CDM. The Planck 2018 data \cite{Planck2018VI} are consistent with $\Lambda$CDM, but they also show some anomalies that could hint at new physics, such as the smoothness of the temperature and polarisation spectra at the acoustic peaks, the so-called lensing anomaly \cite{DiValentino2019,Handley2021}.

We revisit the 2018 analysis \cite{Planck2018VI} and compute Bayes factors for the following four one-parameter extensions: the lensing amplitude $A_L$ \cite{Calabrese2008}, the effective number of relativistic species $N_{\rm eff}$, the sum of the neutrino masses $\sum m_\nu$, and the running of the primordial tilt $\mathrm{d}n_s/\mathrm{d}\ln k$. $N_{\rm eff}$ and $\sum m_\nu$ modify the Einstein--Boltzmann solve, whilst $A_L$ multiplies the lensing potential spectrum $C_L^{\phi\phi}$ and $\mathrm{d}n_s/\mathrm{d}\ln k$ modifies the primordial power spectrum. Like Ref.~\cite{Planck2018VI}, we share $\sum m_\nu$ among three neutrinos of equal mass, whereas $\Lambda$CDM keeps the single massive neutrino of $0.06$~eV of the Planck baseline. The two differ at $\sum m_\nu = 0.06$~eV only in how the mass is split, which has negligible impact at Planck sensitivity \cite{Planck2018VI}.

We couple \textsc{Disco} to the Planck 2018 foreground nuisance-marginalised \texttt{plik\_lite} TT, TE, EE, and low-$\ell$ EE likelihood, using the \textsc{Jax}-compatible \textsc{clipy} code \cite{Planck2018V}. Other differentiable CMB likelihoods such as \textsc{candl} \cite{Balkenhol2024} can be coupled in the same way. We sample with the \textsc{blackjax} nested sampler of \citet{Yallup2026} in the \textsc{blackjax} library \cite{Cabezas2024}, which parallelises the replacement step by proposing and evaluating batches of replacement points simultaneously on the GPU, and which \citet{Lovick2025} previously paired with neural emulators for cosmological model comparison on the GPU. We run the sampler with 512 live points, and replace the 128 lowest likelihood points at a time by slice sampling \cite{Neal2003}. The entire sampling loop is compiled into a single CUDA graph which runs on the GPU without synchronising with the host. We set flat priors on $\omega_b$, $\omega_{\rm cdm}$, $h$, the reionisation redshift, $\ln(10^{10}A_s)$ and $n_s$ over a box 20 to 40 Planck 2018 posterior widths across, a Gaussian prior on the calibration parameter, as well as priors over the extra parameters as shown in table~\ref{tab:extensions}. We run the sampler once for $\Lambda$CDM and each extension, and compute the Bayes factor of each extension versus $\Lambda$CDM $  \ln B = \ln\mathcal{Z} - \ln\mathcal{Z}_{\Lambda{\rm CDM}}$, where a result of $\ln B > 0$ favours the extension and we interpret its size on the Jeffreys scale \cite{Trotta2007}.

\begin{table}[tbp]
  \centering
  \small
  \begin{tabular}{lcccc}
    \toprule
    Parameter & Prior & Posterior & Distance & $\ln B$ against $\Lambda$CDM \\
    \midrule
    $A_L$ & $[0.5, 1.5]$ & $1.171 \pm 0.065$ & $2.6\sigma$ & $+1.78 \pm 0.27$ \\
    $N_{\rm eff}$ & $[2, 4]$ & $2.73 \pm 0.23$ & $1.4\sigma$ & $-0.08 \pm 0.26$ \\
    $\sum m_\nu$ [eV] & $[0, 1]$ & $< 0.28$ & $0.4\sigma$ & $-1.79 \pm 0.27$ \\
    $\mathrm{d}n_s/\mathrm{d}\ln k$ & $[-0.1, 0.1]$ & $0.002 \pm 0.008$ & $0.2\sigma$ & $-2.46 \pm 0.28$ \\
    \bottomrule
  \end{tabular}
  \caption{\label{tab:extensions} Results of one-parameter extensions of $\Lambda$CDM fit to the Planck 2018 \texttt{plik\_lite} TT, TE, EE and low-$\ell$ EE likelihoods. The table shows the flat prior range used, the posterior mean and standard deviation (or for the neutrino mass sum, the $95\%$ upper limit), the distance of the mean from the $\Lambda$CDM value, and the log Bayes factor versus $\Lambda$CDM (positive value favours extension).}
\end{table}

\begin{figure}[tbp]
  \centering
  \includegraphics[width=0.9\textwidth]{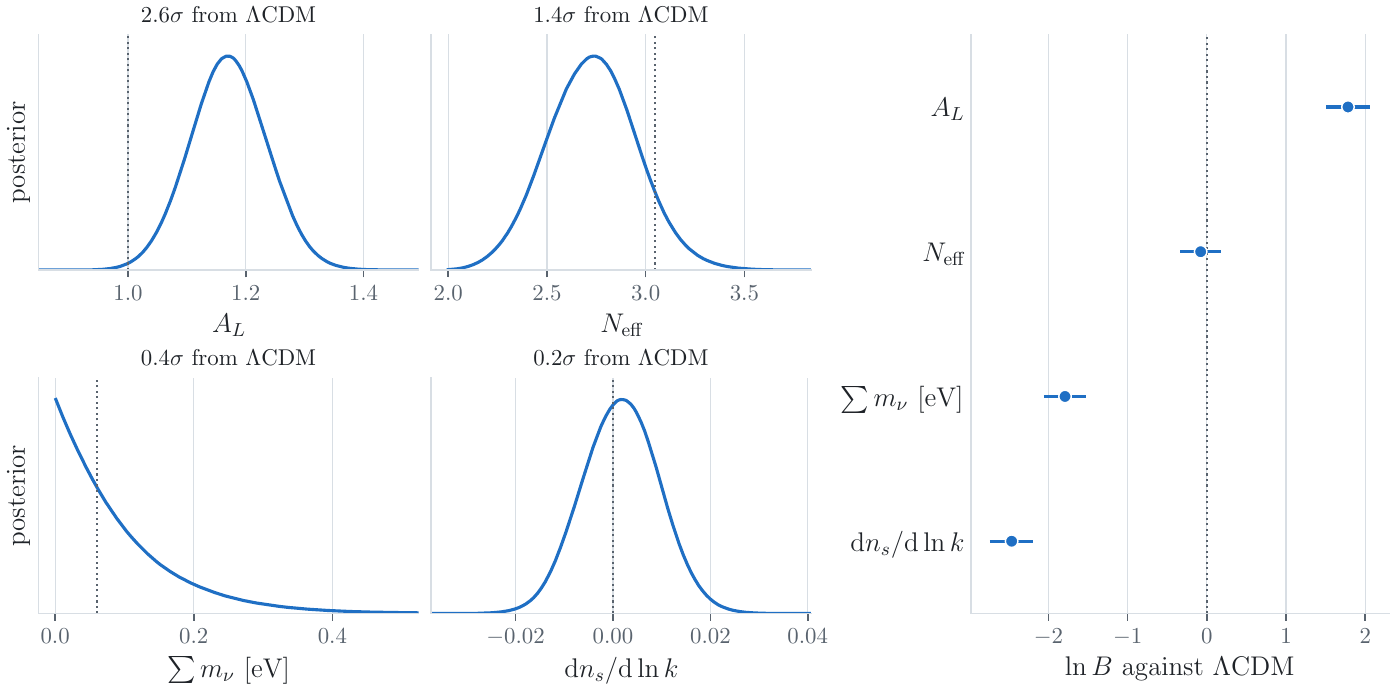}
  \caption{\label{fig:extensions} Left: the marginal posteriors of the extra parameter of each extension, with its $\Lambda$CDM value (dotted). Right: the log Bayes factors of the extensions versus $\Lambda$CDM, with their sampling errors.}
\end{figure}

Each sampling run takes less than 20 minutes including compilation, and solves between 860\,000 and 890\,000 cosmologies on a desktop NVIDIA 4070 SUPER GPU. Table~\ref{tab:extensions} and figure~\ref{fig:extensions} summarise the results. Only the lensing parameter $A_L$ shows a preference over $\Lambda$CDM, and it is a weak one at that with odds of about six to one. The other three extensions are inconclusive or disfavoured, with the neutrino mass and the running strongly so, with no evidence for a neutrino mass beyond the minimum required by oscillation experiments. The results are consistent with the Planck 2018 analysis \cite{Planck2018VI}, but they are obtained in a fraction of the time thanks to \textsc{Disco}'s ability to batch solve cosmologies on the GPU.

\subsection{Profile likelihoods of neutrino masses}
\label{sec:profile_likelihoods}

\enlargethispage*{2\baselineskip}
Neutrino oscillation experiments require the three neutrino masses to sum to at least $0.06$~eV in the normal ordering and $0.10$~eV in the inverted ordering \cite{Esteban2020}. Planck 2018 CMB data, when combined with the baryon acoustic oscillations (BAO) from DESI DR2, gives $95\%$ upper limits close to the first of these \cite{DESI2025}, and several previous works have found that the likelihood keeps rising towards zero mass and beyond it \cite{Craig2024,Green2024,Elbers2024,NaredoTuero2024,Elbers2025}, resulting in the \mbox{so-called neutrino mass tension}. A marginal posterior cannot show such a preference as it will be cut off at its prior boundaries. Such a prior volume effect is well-known problem in cosmology \cite{GomezValent2022,Herold2022} and can bias the inferred posterior mean and model evidence.

The profile likelihood \cite{Planck2014XVI,Herold2022,Karwal2024,Herold2025} is a prior-independent alternative that measures only the quality of the fit to data, which can help determine whether or not our choice of prior is driving the results we obtain. It is defined as the likelihood at each point of the parameters of interest $\boldsymbol{\theta}$, maximised over all nuisance parameters $\boldsymbol{\psi}$:

\begin{equation}
  \mathcal{L}_{\rm p}(\boldsymbol{\theta}) = \max_{\boldsymbol{\psi}}\,\mathcal{L}(\boldsymbol{\theta},\boldsymbol{\psi})\,.
  \label{eq:profile}
\end{equation}

Computing the profile likelihood is therefore a parallel optimisation problem, which \textsc{Disco} is well-suited to because it can solve for the values, first and second derivatives of a large batch of points in the parameter space at once. In our implementation, we use a full Newton optimiser \cite{Nocedal2006} that takes steps $\boldsymbol{\psi} \leftarrow \boldsymbol{\psi} + \bigl(-\nabla_{\boldsymbol{\psi}}\nabla_{\boldsymbol{\psi}}^{\mathsf{T}}\ln\mathcal{L}\bigr)^{-1}\nabla_{\boldsymbol{\psi}}\ln\mathcal{L}$ using a Hessian and gradient computed via auto-differentiation and forward sensitivity analysis instead of imprecise finite differences.

\begin{figure}[tbp]
  \centering
  \includegraphics[width=0.7\textwidth]{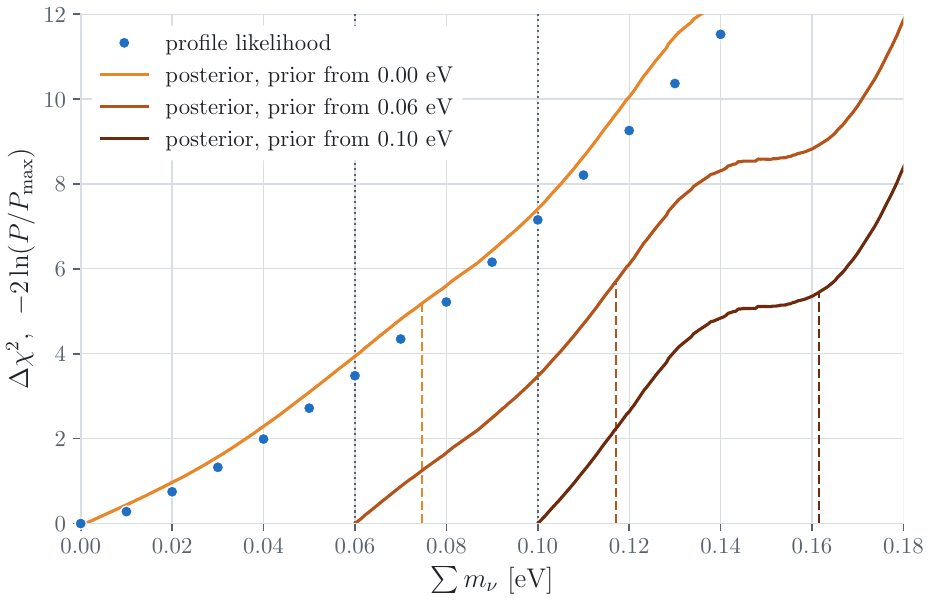}
  \caption{\label{fig:neutrino_profile} The profile likelihood of the sum of the neutrino masses from Planck 2018 \texttt{plik\_lite} and DESI DR2 BAO (markers), as $\Delta\chi^2$ above its smallest value, which lies at zero mass, and the marginal posterior for a flat prior that starts at zero and at each of the smallest sums of the normal and the inverted ordering (dotted), as $-2\ln(P/P_{\max})$ with its $95\%$ upper limit (dashed). For a Gaussian likelihood with flat priors, $-2\ln(P/P_{\max})$ equals $\Delta\chi^2$.}
\end{figure}

We fit $\Lambda$CDM with three neutrinos of equal mass to the same Planck \texttt{plik\_lite} likelihood of section~\ref{sec:model_comparison} and DESI DR2 distance ratios from \citet{DESI2025} and marginalise over the six $\Lambda$CDM and one Planck calibration parameter. Each profile consists of 16 points which we maximise as one batch using \textsc{Disco}, which takes around $10$~seconds on an NVIDIA 4070 SUPER after compilation. Figure~\ref{fig:neutrino_profile} shows that the profile decreases all the way to zero mass and has no minimum at positive mass. Rather, a parabola fit through its points has its minimum at a rather unphysical negative value. The inferred maximum-a-posteriori masses on the other hand shift with the prior boundary, and the posterior means are correspondingly biased. The profile likelihood highlights this prior volume effect at little additional expense over a nested sampling run, thanks to \textsc{Disco}'s parallel optimisation capabilities.

\subsection{Fisher forecasts for the Simons Observatory}
\label{sec:fisher_forecasts}

The Simons Observatory (SO) \cite{SimonsObservatory2019} counts constraining the effective number of relativistic species $N_{\rm eff}$ among its primary science goals. Dark radiation with $\Delta N_{\rm eff}$ of a few tenths has been proposed as a solution to the Hubble tension \cite{Bernal2016,Schoneberg2022}, but the error of Planck, at about $0.2$ \cite{Planck2018VI}, is too large to test this. In this example we forecast the expected error on $N_{\rm eff}$ from SO, using \textsc{Disco}'s precise auto-derived gradients of the power spectra to compute the Fisher matrix.

A Fisher forecast predicts the errors that a future data set will place on parameters $\boldsymbol{\theta}$ from the expected curvature of its log-likelihood at a fiducial cosmology \cite{Jungman1996,Tegmark1997}:

\begin{equation}
  F_{ij} = -\left\langle\frac{\partial^2\ln\mathcal{L}}{\partial\theta_i\,\partial\theta_j}\right\rangle, \qquad \sigma(\theta_i) \ge \sqrt{\left(\mathbf{F}^{-1}\right)_{ii}}\,.
  \label{eq:fisher}
\end{equation}

The Cram\'er--Rao bound on the right is the smallest error on $\theta_i$ after marginalising over the other parameters. For Gaussian fields $(T, E, \kappa)$ observed over a fraction $f_{\rm sky}$ of the sky, with a covariance $\mathbf{C}_\ell$ of signal plus noise, the average over data has a closed form \cite{Tegmark1997,Eisenstein1999},

\begin{equation}
  F_{ij} = f_{\rm sky}\sum_\ell\frac{2\ell + 1}{2}\,{\rm Tr}\left[\mathbf{C}_\ell^{-1}\,\frac{\partial\mathbf{C}_\ell}{\partial\theta_i}\,\mathbf{C}_\ell^{-1}\,\frac{\partial\mathbf{C}_\ell}{\partial\theta_j}\right].
  \label{eq:fisher_fields}
\end{equation}

Using finite differences to compute the derivatives of the observables is a common approach, but it is prone to numerical noise and requires careful tuning of the step size. \textsc{Disco}'s auto-derived gradients are, on the other hand, precise and quick to compute. For the seven parameters of $\Lambda$CDM plus $N_{\rm eff}$, the Jacobian of the lensed TT, TE and EE spectra and the lensing convergence spectrum $C_L^{\kappa\kappa}$ at 3000 multipoles takes just $0.22$~s on an NVIDIA 4070 SUPER, after compilation.

\begin{figure}[tbp]
  \centering
  \includegraphics[width=\textwidth]{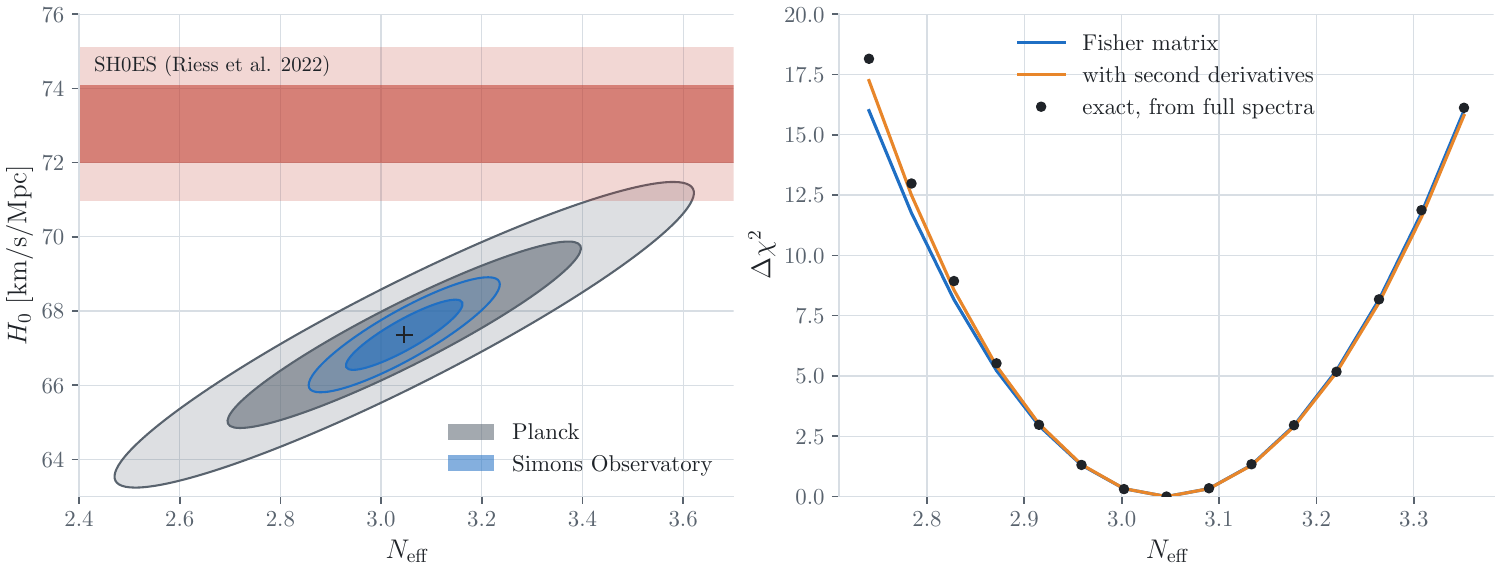}
  \caption{\label{fig:relics} Left: forecast $1\sigma$ and $2\sigma$ ($68.3\%$ and $95.4\%$) regions of $N_{\rm eff}$ and $H_0$ for Planck (grey) and the Simons Observatory (blue), with the $1\sigma$ regions shaded darkly and the $2\sigma$ regions lightly, about a fiducial Planck 2018 cosmology (cross). The bands mark the $1\sigma$ (dark) and $2\sigma$ (light) ranges of $H_0 = 73.04 \pm 1.04$~km\,s$^{-1}$\,Mpc$^{-1}$ that SH0ES measures from type Ia supernovae calibrated by Cepheids \cite{Riess2022}. Right: the expected $\Delta\chi^2$ of the Simons Observatory along $N_{\rm eff}$, with the other parameters at their conditional means, from the Fisher matrix, from the expansion with second derivatives, and exactly from the full spectra of a batch of cosmologies (points).}
\end{figure}

In figure~\ref{fig:relics} we forecast the expected error the Large Aperture Telescope of SO will place on $N_{\rm eff}$ and $H_0$, using the Fisher matrix of equation~\eqref{eq:fisher_fields} applied to the lensed TT, TE and EE spectra and $C_L^{\kappa\kappa}$ at $40 \le \ell \le 3000$ over $f_{\rm sky} = 0.4$, and using the collaboration's baseline noise curves after component separation.\footnote{\url{https://github.com/simonsobs/so_noise_models}, version 3.1.0.} We neglect the correlations of $\kappa$ with $T$ and $E$ and the covariance that lensing induces between the spectra. For comparison, we also compute the Fisher matrix of \texttt{plik\_lite}, a Gaussian likelihood of the binned spectra $\mathbf{m}$ with fixed covariance $\boldsymbol{\Sigma}$, as $F_{ij} = \partial_i\mathbf{m}^\top\boldsymbol{\Sigma}^{-1}\partial_j\mathbf{m}$, with the Planck calibration marginalised (shown in grey). We fix the helium fraction $Y_{He}$ to the Planck 2018 fiducial value to avoid having to include a BBN model in what is otherwise a minimal demonstration, which results in some overestimation of the error compared to the official Planck analysis \cite{Planck2018VI} and SO forecast \cite{SimonsObservatory2019},.

We predict that the SO LAT will lower the error on $N_{\rm eff}$ by a factor of three, close to the collaboration's own baseline forecast \cite{SimonsObservatory2019}, as well as the error on $H_0$ since the two are degenerate in the CMB. The new error will be small enough to rule out dark radiation as a solution to the Hubble tension to nearly $5\sigma$ from the CMB alone. To test whether the likelihood is Gaussian enough for the Fisher matrix to hold, we differentiate the forward-mode Jacobian once more to obtain the second derivatives of the spectra, which add cubic and quartic terms to the expected $\Delta\chi^2$ \cite{Sellentin2014}, and compute the exact expected $\Delta\chi^2$ from the full spectra of 15 cosmologies along the $N_{\rm eff}$ degeneracy direction, solved as one batch. The right panel of figure~\ref{fig:relics} shows that the Fisher matrix lies within an eighth of the exact $\Delta\chi^2$ even four forecast errors from the fiducial, so the forecast error on $N_{\rm eff}$ is reliable.

\pagebreak[5]
\section{Conclusions}
\label{sec:conclusions}

In this work we have presented a re-engineered version of the \textsc{Disco-EB} Einstein--Boltzmann solver and its extension to the CMB angular power spectra, \textsc{Disco-CMB}. By recognising that the linear perturbation equations are a massive ensemble of small, structurally identical ODEs and mapping each trajectory onto a single GPU thread, and carefully exploiting the sparsity of the system in the compiled code, we achieve up to $\sim\!500\times$ reduction in compute cost relative to \textsc{Class} while preserving end-to-end automatic differentiability and using no physical approximation schemes that complicate the injection of new physics. In addition, the solver's modular structure, Python-only implementation, grid-free approach, and symbolic dependency tracing makes it easy to extend the code with new physics whilst maintaining its performance. We have validated the solver against \textsc{Class} and \textsc{Camb} at the sub-percent level, and demonstrated its utility for efficient Bayesian model comparison, profile likelihood optimisation, and Fisher forecasting.

We emphasise that reduced solve times and computational cost are not ends in of themselves. Rather, they are what make new science feasible: a more efficient solver will let us test a wider range of extended and non-standard models, whilst avoiding simplifying assumptions that are tuned to the standard model, such as the tight-coupling approximation and fixed sampling grids. A faster solver also allows us to evaluate many more likelihoods, which along with the differentiability of the code, opens up the ability to sample from much higher dimensional parameter and latent variable spaces using gradient-based sampling algorithms.

Given the demonstrated speed and accuracy of the presented Einstein--Boltzmann solver, it is well positioned to eventually replace legacy CPU-based codes whenever workloads benefit from massively parallel or batched evaluations. For stage IV CMB and galaxy survey analyses, pipelines residing entirely on the GPU will be crucial, given that their speed bridges some of the gap to emulators without requiring expensive pre-training or lengthy validation procedures, especially when multiple models with different parameters are of interest. More generally, auto-differentiability unlocks gradient-based sampling methods, Fisher forecasts and fast profile likelihood optimizations, while pairing naturally with simulation based inference. Creating a user-friendly differentiable and GPU-based ecosystem for end-to-end cosmological analyses including other components such as N-body, BBN and inflationary solvers will enable rapid inference in cosmology in the next decade.

\acknowledgments

We thank the wider \textsc{Disco-DJ} collaboration for valuable discussions. LB thanks James Alvey for his mentorship and feedback. This work made use of \textsc{Jax} \cite{Bradbury2018} and \textsc{Numba} \cite{Lam2015}, and we
gratefully acknowledge the developers of \textsc{Camb} \cite{Lewis2000}, \textsc{Class} \cite{Lesgourgues2011,Blas2011} and \textsc{nanoCMB} \cite{Moss2026} whose codes informed and validated this work. LB is supported by an STFC Doctoral Training Award. OH acknowledges funding from the Austrian Science Fund (FWF, 10.55776/F101300). NS acknowledges support from the Excellence Cluster ORIGINS which is funded by the Deutsche Forschungsgemeinschaft (DFG, German Research Foundation) under Germany’s Excellence Strategy - EXC-2094/2 - 390783311, 47 as well as the funding through a Fraunhofer-Schwarzschild Fellowship at the LMU.

We used Claude Opus and Fable ranging from versions 4 to 5 to help with substantial portions of the coding, but all fundamental design choices were taken by the authors. The paper was written manually by the authors. The authors take full responsibility for its content.

\bibliographystyle{unsrtnat}
\bibliography{paper}

\end{document}